\documentclass[pdflatex,sn-mathphys-num]{sn-jnl}

 \usepackage{tikz}
 \usetikzlibrary{arrows.meta,calc,positioning,decorations.pathreplacing}

\usepackage[T1]{fontenc}
\usepackage{lmodern}
\usepackage{microtype}
\usepackage{amsmath,amssymb,amsthm,mathtools,bm}
\usepackage{booktabs,tabularx,array,multirow}
\usepackage{graphicx}
\usepackage{caption}
\usepackage{placeins}
\usepackage{enumitem}
\usepackage{xcolor}
\usepackage{cite}
\usepackage{hyperref}
\usepackage{subcaption}
\usepackage[capitalise]{cleveref}
\crefname{equation}{Eq.}{Eqs.}

\renewcommand{\vec}[1]{{\boldsymbol{\mathrm{#1}}}}

\newcommand{\trans}{^{\mathsf T}}

\newcommand{\norm}[1]{\left\lVert #1\right\rVert}
\newcommand{\abs}[1]{\left\lvert #1\right\rvert}

\newcommand{\diag}{\operatorname{diag}}

\newcommand{\kernel}{\operatorname{ker}}

\newcommand{\avg}[1]{\overline{#1}}
\newcommand{\Ifrm}{\mathcal I}
\newcommand{\Rfrm}{\mathcal R}
\newcommand{\QIR}{\mathbf Q_{\Ifrm\leftarrow\Rfrm}}
\newcommand{\bmalpha}{\vec{\alpha}}
\newcommand{\bmPhi}{\vec{\Phi}}
\newcommand{\bmd}{\vec{d}}
\newcommand{\bmu}{\vec{u}}
\newcommand{\bmq}{\vec{q}}
\newcommand{\bmb}{\vec{b}}
\newcommand{\bmc}{\vec{c}}
\newcommand{\bmeta}{\vec{\eta}}
\newcommand{\bmx}{\vec{x}}
\newcommand{\bme}{\vec{e}}
\newcommand{\bmzero}{\vec{0}}
\newcommand{\RR}{\hat{\vec R}}
\newcommand{\SSS}{\hat{\vec S}}
\newcommand{\WW}{\hat{\vec W}}

\title{\textbf{Perturbed Low-Thrust Transfers with Gauged Orbital Elements}}
\author{Pini Gurfil\footnote{Professor, Shirley and Burt Harris Academic Chair, The Stephen B. Klein Faculty of Aerospace Engineering; pgurfil@technion.ac.il.}} 
\affil{\it Technion–Israel Institute of Technology, 3200003 Haifa, Israel}

\begin{document}

\abstract{
Low-thrust orbital transfers in a perturbed environment are commonly formulated with osculating elements, either classical or equinoctial, requiring controllers to dominate, average, or otherwise accommodate perturbation-induced effects. Yet no general analytical framework has exploited the gauge freedom, appearing in the Lagrange and Gauss variational equations, for facilitating orbit transfer by reshaping orbital perturbations. This paper introduces the gauged orbital elements (GOEs) as state variables, allowing feedback control of low-thrust orbital transfer under arbitrary perturbations. The GOEs are non-osculating orbital elements, obtained by introducing a three-dimensional gauge velocity into the variational equations. Exact gauge-generalized variational equations are developed in inertial and RSW forms. The freedom of choosing the gauge velocity is used for removing the perturbation-induced acceleration from the control Lyapunov function derivative, yielding a simple Lyapunov feedback law without direct perturbation cancellation. Low-Earth-orbit simulations with the $J_2$ perturbation demonstrate convergence to desired target states with electric-propulsion-compatible acceleration and substantially lower peak acceleration than a robust osculating-element controller, derived as a baseline for performance comparison.
}

\maketitle

\noindent\textbf{Keywords:} gauged orbital elements; non-osculating elements; gauge-generalized variational equations; orbital transfer; Lyapunov control.

\section*{List of symbols}
\begin{tabularx}{\textwidth}{@{}>{$}l<{$} X@{}}
\mathbf A,\mathbf B & orbital-element Jacobians\\
a,e,i,\Omega,\omega & semimajor axis, eccentricity, inclination, right ascension of ascending node, and argument of periapsis\\
\bmalpha & vector of gauged orbital elements\\
\bmalpha_{\mathrm{osc}} & vector of osculating orbital elements\\
\bmb,\bmc & control and gauge sensitivity vectors in the Lyapunov derivative\\
\bmd & perturbing acceleration vector\\
\bme & controlled-element error\\
\varepsilon_\Phi,\varepsilon_r & gauge and robust-controller boundary-layer parameters\\
\bmeta & gauge-shaping vector\\
\Ifrm,\Rfrm & inertial and RSW frames\\
J_2 & second zonal harmonic coefficient\\
M,E,f,\theta & mean anomaly, eccentric anomaly, true anomaly, and argument of latitude\\
\mu & gravitational parameter\\
\mathbf P,\mathbf K,\mathbf K_r & positive-definite weighting, GOE-feedback-gain, and robust-baseline-gain matrices\\
p,h,n,r & semilatus rectum, specific angular-momentum magnitude, mean motion, and orbital radius\\
\bmPhi & gauge-velocity vector\\
\QIR & rotation matrix from RSW to inertial coordinates\\
\bmq & total inertial derivative of the gauge vector, resolved in the selected frame\\
R_E & mean equatorial radius\\
\mathbf S & controlled-element matrix\\
\bmu & control-acceleration vector\\
\bmx,\bmx_d & controlled element vector and its target value\\
\end{tabularx}

\section{Introduction}\label{sec:introduction}

Low-thrust orbital transfer has been increasingly used in space missions, because electric propulsion can exchange transfer time for propellant efficiency. The corresponding orbital control problem, however, is intrinsically multi-revolutional and strongly nonlinear. Classical approaches for designing low-thrust orbital transfer include averaged analytical steering laws, direct collocation, indirect optimal control, and feedback laws constructed from instantaneous osculating elements. Representative developments range from optimal-control reformulations of Edelbaum-type transfers \citep{Kechichian1997,Kechichian2006,CasalinoColasurdo2007}, through higher-order collocation \citep{HermanSpencer2002}, to element-rate-based Lyapunov and candidate-function laws \citep{Petropoulos2004,Gurfil2003Control,Gurfil2007LowThrust}. More recent work deliberately exploits natural nodal precession or combines Lyapunov control with final-approach and actuator-constraint mechanisms \citep{Cerf2016,WenEtAl2021,PushkovEtAl2025}. These methods are useful, but the inclusion of arbitrary perturbations usually enters as an additional force-model term that must be cancelled, dominated, averaged, or incorporated into a problem-specific orbital control construction \citep{dong2025resonant}.

The difficulty can be seen directly in the Gauss variational equations (GVEs). In a Keplerian environment, the geometric elements are constant in the absence of control, and a quadratic element-error Lyapunov function admits simple damping feedback \citep{Gurfil2007LowThrust}. Under perturbations, however, the same elements acquire a time variation. The derivative of the candidate Lyapunov function then contains a term of indefinite sign. Robust feedback control can dominate this term when a bound on the perturbing acceleration is known, but the resulting control is often non-smooth in its ideal form, conservative when the bound is loose, and potentially fuel-expensive because the perturbation is mostly rejected through physical thrust.

A distinct line of research revealed that the standard osculating orbital-element set is not unique in modelling perturbed orbital motion. Variation of parameters introduces six time-dependent elements to represent a three-dimensional second-order differential equation for the physical trajectory. Three supplementary conditions must therefore be selected. The customary Lagrange constraint sets these conditions to zero, and produces the widely-used osculating orbital elements. However, Efroimsky showed that this choice is arbitrary rather than a physical necessity \citep{Efroimsky2005}, and represents \emph{gauge symmetry} of the variational equations. Any deviation from the Lagrange constraint leads to non-osculating orbital elements. Efroimsky and Goldreich developed the corresponding gauge symmetry in Hamilton--Jacobi, Lagrange, and Delaunay formulations, including the nontrivial relation between osculation and canonicity under velocity-dependent perturbations \citep{EfroimskyGoldreich2003,EfroimskyGoldreich2004}. The same machinery was used to simplify dynamics in precessing frames \citep{Efroimsky2005Precessing}, to reinterpret finite-dimensional dynamical systems \citep{Gurfil2007Gauge,Gurfil2007Rescriptive}, to construct mean non-osculating representations of $J_2$-perturbed motion \citep{Gurfil2004J2}, and to analyze variable-mass, astrophysical mass-transfer, and post-Newtonian problems \citep{GurfilBelyanin2008,DosopoulouKalogera2016,GurfilEfroimsky2022}. Related modern element sets also exploit non-osculating conics to improve propagation or uncertainty behavior \citep{BauEtAl2021,HernandoAyusoEtAl2023}, but using a completely different mathematical formalism.

The present work combines these two pillars. The central proposition is that gauge freedom can be used as a control-coordinate design mechanism. Rather than commanding thrust to dominate every perturbation contribution in the derivative of an orbital-error function, the gauge is selected so that the perturbation-induced term is tangent to the Lyapunov level sets. In other words, the gauge freedom is used to remove the perturbation terms from the derivative of the control Lyapunov function. A simple transpose feedback then dissipates the Lyapunov function. The physical trajectory and perturbing force are not altered; only their representation in element space is changed. We refer to the resulting non-osculating variables as \emph{gauged orbital elements} (GOEs).

We first state the exact gauge-generalized variational equations in inertial matrix form and in RSW-component form for the classical orbital elements. The distinction between a total inertial derivative of the gauge vector and the derivative of its components in the rotating RSW frame is made explicit. A control Lyapunov function is constructed in such a way that the gauge function cancels the perturbation terms appearing in the Lyapunov derivative. The construction imposes only one scalar condition, irrespective of the number of selected controlled elements, and retains a two-dimensional gauge-design freedom. A Lyapunov-stability theorem and the additional invariance requirement for asymptotic convergence are established. The physical interpretation of GOEs is quantified through an osculating-to-gauged orbital element transformation. It is shown that for a perturbation of order $\epsilon$, a bounded gauge of order $\epsilon$ produces element differences of order $\epsilon$; in the $J_2$ case, the mean offset is generically of order $J_2$. Finally, the GOE controller is compared with a conventional robust osculating-element controller. The comparison exposes the fundamental contrast: the GOE construction removes the perturbation from the Lyapunov derivative mathematically, whereas the robust baseline attempts to dominate it physically.

\section{Dynamical Models}\label{sec:models}

This section develops the dynamical framework underlying the proposed gauged-orbital-element formulation. We first derive the gauge-generalized Lagrange and Gauss variational equations in inertial and RSW coordinates, including the proper treatment of the gauge-velocity derivative in the rotating frame, and then establish the transformation between osculating and gauged orbital elements. We also examine the magnitude and mean behavior of this transformation for small perturbations, with particular emphasis on the \(J_2\) problem.

\subsection{Gauged Orbital Elements}

Let $\Ifrm$ be an inertial frame centered at the attracting body. The dynamics in this inertial frame are written as
\begin{equation}
\ddot{\vec r}
=-\frac{\mu}{r^3}\vec r
+\bmd
+\bmu,
\label{eq:cartesian_eom}
\end{equation}
where $\vec r$ is the position vector, $\mu$ is the gravitational parameter, $r=\|\vec r\|$, $\bmd$ is an arbitrary perturbing acceleration vector, and $\bmu$ is the control acceleration vector. Let the Keplerian solution of \cref{eq:cartesian_eom}, obtained for $\bmd=\bmu=\vec 0$, be written as
\begin{equation}
 \vec r=\vec f(t,\bmalpha),
\qquad
\vec g(t,\bmalpha)
= \frac{\partial }{\partial t}\vec f(t,\bmalpha) ,
\label{eq:kepler_map}
\end{equation}
where
\begin{equation}
\bmalpha=\begin{bmatrix}a&e&i&\Omega&\omega&M_0\end{bmatrix}\trans
\label{eq:alpha_def}
\end{equation}
is the classical orbital element vector: $a$ is the semimajor axis, $e$ is the eccentricity, $\Omega$ is the right ascension of the ascending node, and $\omega$ is the argument of periapsis \citep{GurfilSeidelmann2016}. The sixth element may be taken as a mean-anomaly-at-epoch variable \citep{GurfilEfroimsky2022}, i.e.
\begin{equation}\label{eq:M0}
  M_0 = M-\int_{t_0}^t n (\tau)\mathrm{d} \tau
\end{equation}
where $n$ is the mean motion and $t_0$ is the epoch. To solve for the perturbed, controlled motion, the standard procedure is to use variation of parameters (VOP), i.e., endow the constant orbital elements $\bmalpha$ with time variation \citep{Battin}. When the constants in \cref{eq:kepler_map} are written as functions of time,
\begin{equation}\label{eq:vop}
\dot{\vec r}
=\vec g
+\sum_{j=1}^{6}\frac{\partial\vec f}{\partial\alpha_j}\dot\alpha_j.
\end{equation}
The term
\begin{equation}
\bmPhi
\triangleq
\sum_{j=1}^{6}\frac{\partial\vec f}{\partial\alpha_j}\dot\alpha_j,
\label{eq:gauge_definition}
\end{equation}
appearing in \cref{eq:vop}, is usually taken as zero, $\bmPhi \equiv \vec 0$, which leads to the familiar textbook variational equations \citep{Battin} and the widely-used osculating orbital elements. However, the choice of $\bmPhi$ is actually arbitrary. Any choice of $\bmPhi \ne \vec 0$, leads to the relation
\begin{equation}
\dot{\vec r}
=\vec g+\bmPhi.
\label{eq:physical_velocity}
\end{equation}
The three-dimensional vector $\bmPhi$ is termed \emph{gauge velocity}. The usual choice $\bmPhi\equiv\bmzero$ is called the \emph{Lagrange gauge}, corresponding to the way in which Lagrange developed his planetary equations.\footnote{Lagrange formally introduced the constraint that the instantaneous velocity of a perturbed Keplerian orbit precisely equals the velocity along an osculating Keplerian conic in his \textit{Mémoire sur la théorie des variations des éléments des planètes, et en particulier des variations des grands axes de leurs orbites}. This seminal text was presented to the Institut de France on August 22, 1808, and originally published in the 1809 volume of the \textit{Mémoires de la Classe des Sciences Mathématiques et Physiques de l'Institut de France} (pp.~1--80). The explicit formulation and derivation of this specific gauge condition can be located in Volume VI of the \textit{Œuvres de Lagrange} (Gauthier-Villars, 1877) on pages 726--731.} 
 A nonzero gauge produces a sequence of Keplerian conics passing through the physical position but not tangent, in configuration space, to the physical trajectory. Hence, the resulting orbit is parameterized by a set of \emph{non-osculating} orbital elements. We will refer to this set of orbital elements as \emph{gauged orbital elements} (GOEs). The geometry of osculating and non-osculating conics is shown in \cref{fig:diagram}.

The hidden symmetry embodied in the variational equations was first noted by Efroimsky \citep{Efroimsky2005,EfroimskyGoldreich2003,EfroimskyGoldreich2004}, leading to a new line of inquiry, wherein the GOEs were used for a number of modelling applications \citep{GurfilEfroimsky2022,Gurfil2004J2,GurfilBelyanin2008}. As noted above, the purpose of this work is to develop a new application of GOEs for controlling perturbed orbital transfer. The initial step is differentiation of \cref{eq:physical_velocity}, followed by substitution into \cref{eq:cartesian_eom}, which gives the two exact VOP relations
\begin{subequations}\label{eq:vop_pair}
\begin{align}
\sum_{j=1}^{6}\frac{\partial\vec f}{\partial\alpha_j}\dot\alpha_j
&=\bmPhi,
\label{eq:vop_position}\\
\sum_{j=1}^{6}\frac{\partial\vec g}{\partial\alpha_j}\dot\alpha_j
&=\bmd+\bmu
-\dot\bmPhi.
\label{eq:vop_velocity}
\end{align}
\end{subequations}

\subsection{Gauge-Generalized Lagrange Planetary Equations}

The orbital elements are locally algebraic functions of the Keplerian phase-space state $(\vec r,\vec g)$. Define
\begin{equation}
\mathbf A(\bmalpha,t)
\equiv
\frac{\partial\bmalpha}{\partial \vec g },
\qquad
\mathbf B(\bmalpha,t)
\equiv
\frac{\partial\bmalpha}{\partial \vec r }.
\label{eq:AB_inertial_def}
\end{equation}
To assemble Eqs.~\eqref{eq:vop_pair} into a single expression, we
take the dot product of \cref{eq:vop_position} with $\partial\alpha_j/\partial\vec f$ and
\cref{eq:vop_velocity} with $\partial\alpha_j/\partial\vec g$, and add the two resulting
expressions. This yields \citep{GurfilEfroimsky2022}
\begin{equation}
\dot{\bmalpha}
=\mathbf A
\left(\bmd+\bmu-\dot\bmPhi\right)
+ \mathbf B \bmPhi,
\label{eq:inertial_gauge_gve}
\end{equation}
where
\begin{equation}
\dot\bmPhi
\equiv
\frac{\mathrm{d}\bmPhi}{\mathrm{d}t}  = \frac{\partial\bmPhi}{\partial t}
+\frac{\partial\bmPhi}{\partial\bmalpha}\dot{\bmalpha}
\label{eq:q_inertial}
\end{equation}
is the total inertial derivative. We can rewrite \cref{eq:inertial_gauge_gve} with
\begin{equation}
\mathbf A(\bmalpha,t)
=
\vec P\trans\left[\frac{\partial\vec r}{\partial \bmalpha }\right]\trans,
\qquad
\mathbf B(\bmalpha,t)
=
-\vec P\trans\left[\frac{\partial\vec g}{\partial \bmalpha }\right]\trans
\label{eq:lpe}
\end{equation}
where $\vec P$ is the Poisson matrix \citep{Battin}, so for the Lagrange constraint $\bmPhi\equiv\vec 0$, \cref{eq:inertial_gauge_gve} recovers the well-known form of the Lagrange planetary equations (which are usually written with the additional assumption that $\vec d = \nabla R(\vec r)$, where $R(\vec r)$ is some position-pendent potential). Thus, \cref{eq:inertial_gauge_gve}, with the matrices given by either \cref{eq:AB_inertial_def} or \cref{eq:lpe}, is a generalization of the Lagrange planetary equations for a nonzero gauge; the orbital elements appearing in \cref{eq:AB_inertial_def}, are, therefore, the non-osculating GOEs. We note the obvious fact that, while the orbital element representation has changed, this modified representation has no effect on the physical position and velocity, only the representation of the latter in the tangent space.

There are two ways of using the gauge freedom appearing in \cref{eq:inertial_gauge_gve}. In a {dynamic-gauge} realization, $\bmPhi$ is appended to the state and $\dot\bmPhi$ is prescribed by an auxiliary differential equation. In a {state-dependent-gauge} realization, $\bmPhi=\bmPhi(\bmalpha,t)$ is prescribed algebraically. 
 The dynamic-gauge form is preferable for the present application, because the gauge derivative then becomes a design variable.

\subsection{Gauged-Generalized Gauss Variational Equations}

A form of the Gauss variational equations (GVE) that includes the gauge terms was first presented by Ref.~\citep{GurfilEfroimsky2022}. The derivation will be repeated here in a compact form, including a corrected expression for one of the Gauss matrix coefficients.

\begin{figure}[htbp!]
\centering
\includegraphics[width=.8\textwidth]{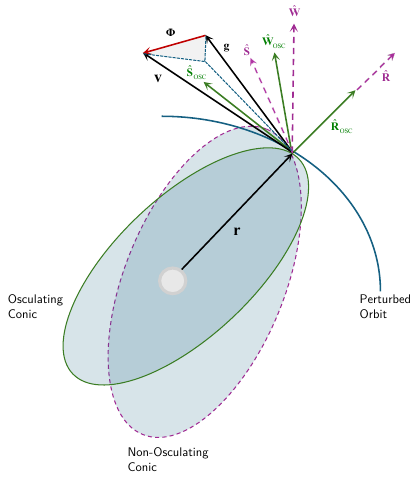}
\caption{Osculating and non-osculating parameterizations of a perturbed orbit, shown with their respective RSW frames}
\label{fig:diagram}
\end{figure}

Let $\Rfrm$ denote the instantaneous RSW frame associated with the current GOE conic. As illustrated by \cref{fig:diagram}, the GOE-associated RSW frame is not necessarily identical to the conventional osculating RSW frame  \citep{Battin}, because its \(\hat{\vec  W}\)-axis is normal to the gauged Keplerian conic:
\begin{equation}\label{}
\hat{\mathbf R} \equiv\frac{\mathbf r}{r},\qquad \hat{\mathbf W} \equiv \frac{\mathbf r\times\mathbf g} {\|\mathbf r\times\mathbf g\|}, \qquad \hat{\mathbf S} \equiv\hat{\mathbf W}\times\hat{\mathbf R}.
\end{equation}
%
\noindent Let
%
\begin{equation}
\QIR
=\begin{bmatrix}\RR&\SSS&\WW\end{bmatrix}.
\end{equation}
be the rotation matrix from $\mathcal R$ to $\mathcal I$. For any physical vector $\vec z$,
\begin{equation}
\vec z=\QIR{}^{\Rfrm}\vec z,
\qquad
{}^{\Rfrm}\vec z=\QIR\trans\vec z.
\end{equation}
The inertial and RSW element Jacobians satisfy
\begin{equation}
\mathbf A=\mathbf A^{\Rfrm}\QIR\trans,
\qquad
\mathbf B=\mathbf B^{\Rfrm}\QIR\trans.
\label{eq:AB_frame_transform}
\end{equation}
Consequently, the gauge-generalized GVE are written in matrix form as
\begin{equation}
\dot{\bmalpha}
=\mathbf A^{\Rfrm}
\left({}^{\Rfrm}\bmd+{}^{\Rfrm}\bmu-{}^{\Rfrm}\bmq\right)
+\left(\mathbf B^{\Rfrm}{}\right){}^{\Rfrm}\bmPhi,
\label{eq:rsw_gauge_gve}
\end{equation}
where, applying the derivative rule in a rotating frame,
\begin{equation}
{}^{\Rfrm}\bmq
\equiv
\QIR\trans\frac{\mathrm{d}\bmPhi}{\mathrm{d}t} ={}^{\Rfrm}\dot{\bmPhi}
+{}^{\Rfrm}\vec\omega_{\Rfrm/\Ifrm}
\times{}^{\Rfrm}\bmPhi.
\label{eq:q_rsw_def}
\end{equation}
%
Writing $\theta=\omega+f$, the exact angular velocity of the element-defined RSW frame, resolved in RSW, is
\begin{equation}
{}^{\Rfrm}\vec\omega_{\Rfrm/\Ifrm}
=
\begin{bmatrix}
\dot i\cos \theta+\dot\Omega\sin i\sin \theta\\
-\dot i\sin \theta+\dot\Omega\sin i\cos \theta\\
\dot \theta +\dot\Omega\cos i
\end{bmatrix}.
\label{eq:rsw_omega}
\end{equation}
%
%
Let
\begin{equation}
p=a(1-e^2),\qquad h=\sqrt{\mu p},\qquad
r=\frac{p}{1+e\cos f},\qquad
n=\sqrt{\frac{\mu}{a^3}}.
\label{eq:orbital_aux}
\end{equation}
For the element vector \eqref{eq:alpha_def}, the exact RSW acceleration Jacobian is
\begin{equation}
\mathbf A^{\Rfrm}=
\begin{bmatrix}
\dfrac{2a^2e\sin f}{h} & \dfrac{2a^2p}{hr} & 0\\[2.0ex]
\dfrac{p\sin f}{h} & \dfrac{(p+r)\cos f+re}{h} & 0\\[2.0ex]
0&0&\dfrac{r\cos \theta}{h}\\[2.0ex]
0&0&\dfrac{r\sin \theta}{h\sin i}\\[2.0ex]
-\dfrac{p\cos f}{he} & \dfrac{(p+r)\sin f}{he} & -\dfrac{r\sin \theta\cos i}{h\sin i}\\[2.4ex]
\dfrac{(1-e^2)(-2e+\cos f+e\cos^2 f)}{nae(1+e\cos f)} &
-\dfrac{(1-e^2)(2+e\cos f)\sin f}{nae(1+e\cos f)} & 0
\end{bmatrix}.
\label{eq:A_RSW}
\end{equation}
where $f$ is the true anomaly. The corresponding position Jacobian is
\begin{equation}
\mathbf B^{\Rfrm}=
\begin{bmatrix}
\dfrac{2a^2}{r^2} & 0 & 0\\[2.0ex]
\dfrac{(\cos f+e)(1+e\cos f)}{p} & \dfrac{\sin f}{a} & 0\\[2.0ex]
0&0&\dfrac{\sin \theta+e\sin\omega}{p}\\[2.0ex]
0&0&-\dfrac{\cos \theta+e\cos\omega}{p\sin i}\\[2.0ex]
\dfrac{\sin f(1+e\cos f)}{pe} & -\dfrac{\cos f+e}{pe} & \dfrac{(\cos \theta+e\cos\omega)\cot i}{p}\\[2.4ex]
-\dfrac{(1+e\cos f+e^2)\sin f}{ae\sqrt{1-e^2}} &
\dfrac{\sqrt{1-e^2}\cos f}{ae} & 0
\end{bmatrix}.
\label{eq:B_RSW}
\end{equation}
The first five rows reproduce the gauge-generalized classical-element equations in Ref.~\citep{GurfilEfroimsky2022}, after algebraic simplification of the coefficients. The radial entry in the sixth row of \cref{eq:B_RSW} follows from direct differentiation of $M(E,e)=E-e\sin E$, where $E$ denotes the eccentric anomaly, and is the corrected expression used herein. 

The anomaly relations used to evaluate \cref{eq:A_RSW,eq:B_RSW} without quadrant ambiguity are
\begin{subequations}\label{eq:anomaly_relations}
\begin{align}
\cos f&=\frac{\cos E-e}{1-e\cos E},\\
\sin f&=\frac{\sqrt{1-e^2}\sin E}{1-e\cos E},\\
M&=E-e\sin E.
\end{align}
\end{subequations}
An important implementation subtlety should be considered.  Reference \citep{GurfilEfroimsky2022} defines an epoch-type phase through \cref{eq:M0}. The implementation that accompanies the present development propagates
\begin{equation}
\lambda=M-n(t-t_0).
\label{eq:lambda_code}
\end{equation}
When $a$ varies, \cref{eq:lambda_code} is a different coordinate because $n=n(a)$. Let $\vec a^{(j)},\,\vec b^{(j)}$ denote the $j$-th row of $\mathbf A^{\Rfrm}$ and $\mathbf B^{\Rfrm}$, respectively. Defining
\begin{equation}
\gamma(t)=\frac{3n(t-t_0)}{2a},
\end{equation}
the matrices used with $\lambda$ are obtained from \cref{eq:A_RSW,eq:B_RSW} by replacing
\begin{equation}
\mathbf a^{(6)}\leftarrow
\mathbf a^{(6)}+\gamma\mathbf a^{(1)},
\qquad
\mathbf b^{(6)}\leftarrow
\mathbf b^{(6)}+\gamma\mathbf b^{(1)}.
\label{eq:lambda_row_correction}
\end{equation}
In this way, the GVE do not include the usual ``drift'' column associated with the fast variable \citep{Gurfil2007LowThrust}. The eccentric-anomaly equation then becomes
\begin{equation}
\dot E=
\frac{n+(t-t_0)\dot n+\dot\lambda+\dot e\sin E}
{1-e\cos E},
\qquad
\dot n=-\frac{3n}{2a}\dot a.
\label{eq:E_dot_lambda}
\end{equation}

\subsection{Osculating-to-Gauged Element Transformation}\label{sec:element_transform}

For a specified gauge, the GOEs and the osculating elements represent the same physical state. The exact relations are (cf. \cref{eq:physical_velocity})
\begin{subequations}\label{eq:exact_element_transform}
\begin{align}
  \vec r
&=\vec f(t,\bmalpha)=\vec f(t,\bmalpha_{\mathrm{osc}}),\\
  \vec v&=\dot{\vec r}=\vec g(t,\bmalpha_{\mathrm{osc}})
 =\vec g(t,\bmalpha)+\bmPhi.
\end{align}
\end{subequations}
Equivalently, if $\mathcal C(\vec r,\vec v)$ denotes the ordinary Cartesian-to-classical-element map, then
\begin{equation}
\bmalpha_{\mathrm{osc}}
=\mathcal C\!\left(\vec f(t,\bmalpha),
\vec g(t,\bmalpha)+\bmPhi\right).
\label{eq:exact_osc_from_goe}
\end{equation}
Conversely, given an osculating state and the gauge associated with the selected gauge convention,
\begin{equation}
\bmalpha
=\mathcal C\!\left(\vec r,
\vec v -\bmPhi\right).
\label{eq:exact_goe_from_osc}
\end{equation}
The transformation is, therefore, gauge-specific: an osculating element set alone does not determine a unique GOE set until the gauge form is fixed. In this context, the initialization $\bmPhi(t_0)=\vec 0$ is convenient, because then the initial conditions specified for the osculating and gauged elements are the same.

To understand the magnitude of differences developing over time between the osculating and gauged elements, let $a_\star$ denote some reference semimajor axis, and define $T_\star=\sqrt {a_\star^3/\mu}$, $V_\star = a_\star/T_\star$. Let $\hat{\bmPhi}=\bmPhi/V_\star$ denote a normalized gauge velocity in a given reference frame, and let the corresponding normalized elements be denoted by $\left(\,\widehat\cdot\,\right)$ (so they include a semimajor axis normalized by $a_\star$). For a first-order small $\|\hat{\bmPhi}\|$, Taylor expansion of \cref{eq:exact_osc_from_goe} at fixed position gives
\begin{equation}
\hat\bmalpha_{\mathrm{osc}}-\hat\bmalpha
=\mathbf A(\hat\bmalpha,t)\hat\bmPhi
+O\left(\|\hat\bmPhi\|^2\right).
\label{eq:first_order_element_transform}
\end{equation}
In the RSW frame, the same expression is
\begin{equation}
\hat\bmalpha_{\mathrm{osc}}-\hat\bmalpha
= \mathbf A^{\Rfrm}(\hat\bmalpha,t) {}^{\Rfrm}\hat\bmPhi
+O\left(\|{}^{\Rfrm}\hat\bmPhi\|^2\right).
\label{eq:first_order_element_transform_rsw}
\end{equation}
Thus, for example,
\begin{subequations}\label{eq:aei_transform}
\begin{align}
\hat a_{\mathrm{osc}}-\hat a
&=\frac{2\hat a^2e\sin f}{\hat h}\hat\Phi_R
 +\frac{2\hat a^2\hat p}{\hat h \hat r}\hat\Phi_S+O(\|{}^{\Rfrm}\hat\bmPhi\|^2),\\
e_{\mathrm{osc}}-e
&=\frac{\hat p\sin f}{\hat h}\hat\Phi_R
 +\frac{(\hat p+\hat r)\cos f+\hat r e}{\hat h}\hat\Phi_S+O(\|{}^{\Rfrm}\hat\bmPhi\|^2),\\
i_{\mathrm{osc}}-i
&=\frac{\hat r\cos \theta}{\hat h}\hat\Phi_W+O(\|{}^{\Rfrm}\hat\bmPhi\|^2).
\end{align}
\end{subequations}
%
%
Because the gauged elements are meaningful only in non-Keplerian dynamics, we must tie the above discussion to an actual perturbation model. To that end, let
\begin{equation}
\bmd
=\epsilon\bmd_1+O(\epsilon^2),
\qquad 0<\epsilon\ll1,
\label{eq:small_perturbation}
\end{equation}
where the dimensional scale is carried by $\bmd_1$. Assume that the gauge equation is initialized with $\hat\bmPhi(t_0)=O(\epsilon)$ and admits a uniformly bounded transition matrix on the considered interval. Standard variation-of-constants estimates then give
\begin{equation}
\hat\bmPhi(t)=O(\epsilon).
\label{eq:phi_order}
\end{equation}
On a compact nonsingular element domain, \cref{eq:first_order_element_transform} implies, therefore,
\begin{equation}
\hat\bmalpha_{\mathrm{osc}}-\hat\bmalpha=O(\epsilon)
\label{eq:element_order}
\end{equation}
For example, for the $J_2$ perturbation, $\epsilon=J_2$, so the instantaneous osculating and gauged elements differ by first-order short-period and possibly constant terms.


\section{Control Law Formulation}\label{sec:control}

This section exploits the gauge freedom developed in \cref{sec:models} to construct a feedback law for an arbitrary-selected subset of orbital elements. A specific gauge is derived so that the perturbation-induced term makes no contribution to the Lyapunov-function derivative, after which the resulting control law, stability properties, gauge-design freedom, numerical regularization, and target-element calibration are developed.

\subsection{Control Lyapunov Function}

Let a subset (or more generally, a set of linear combinations) of the GOEs be selected as controlled states,
\begin{equation}
\bmx=\mathbf S\bmalpha\in\mathbb R^m,
\qquad 1\le m\le6,
\label{eq:selected_elements}
\end{equation}
where $\mathbf S\in\mathbb R^{m\times6}$ has full row rank. The desired GOE target state is $\bmx_d$, and
\begin{equation}
\bme\equiv\bmx-\bmx_d.
\end{equation}
Define
\begin{equation}
\mathbf G\equiv\mathbf S\mathbf A^{\Rfrm},
\qquad
\mathbf H\equiv\mathbf S\mathbf B^{\Rfrm}.
\label{eq:GH_def}
\end{equation}
where the matrices $\mathbf A^{\Rfrm}$ and $\mathbf B^{\Rfrm}$ are given in Eqs.~\eqref{eq:A_RSW} and \eqref{eq:B_RSW}, respectively. Then the controlled-element dynamics, written in RSW coordinates, are
\begin{equation}
\dot{\bmx}
=\mathbf G\left({}^{\Rfrm}\bmd+{}^{\Rfrm}\bmu-{}^{\Rfrm}\bmq\right)
+\mathbf H{}^{\Rfrm}\bmPhi.
\label{eq:selected_dynamics}
\end{equation}
For a constant target state, choose a Lyapunov function candidate as
\begin{equation}
V(\bme)=\frac{1}{2}\bme\trans\mathbf P\bme,
\qquad \mathbf P=\mathbf P\trans\succ\mathbf0.
\label{eq:V}
\end{equation}
The derivative is
\begin{equation}
\dot V
=\bme\trans\mathbf P\mathbf G
\left({}^{\Rfrm}\bmd+{}^{\Rfrm}\bmu-{}^{\Rfrm}\bmq\right)
+\bme\trans\mathbf P\mathbf H{}^{\Rfrm}\bmPhi.
\end{equation}
Introduce the vectors
\begin{equation}
\bmb\equiv\mathbf G\trans\mathbf P\bme,
\qquad
\bmc\equiv\mathbf H\trans\mathbf P\bme.
\label{eq:bc_def}
\end{equation}
Then
\begin{equation}
\dot V
=\bmb\trans\left({}^{\Rfrm}\bmd-{}^{\Rfrm}\bmq\right)
+\bmc\trans{}^{\Rfrm}\bmPhi
+\bmb\trans{}^{\Rfrm}\bmu.
\label{eq:Vdot_pre}
\end{equation}
%
%
The key here is that the gauge freedom can be used to \emph{mathematically eliminate} the presence of the perturbation terms from the Lyapunov function derivative, expressed by the GOEs, which is impossible with the standard osculating elements. This is done by simply imposing
\begin{equation}
\bmb\trans\left({}^{\Rfrm}\bmq-{}^{\Rfrm}\bmd\right)
=\bmc\trans{}^{\Rfrm}\bmPhi.
\label{eq:neutrality_constraint}
\end{equation}
This is one scalar differential equation for the three components of ${}^{\Rfrm}\bmq$, where ${}^{\Rfrm}\bmq$ is the derivative of the gauge velocity as defined in \cref{eq:q_rsw_def}. For $\bmb\ne\bmzero$, i.e., away from the equilibrium $\vec e = \vec 0$, define
\begin{equation}
\mathbf N_{\bmb}
=\mathbf I_3-\frac{\bmb\bmb\trans}{\bmb\trans\bmb}.
\label{eq:Nb}
\end{equation}
Using the well-known general solution form of under-determined linear algebraic equations \citep{meyer2023matrix}, the complete affine family of gauge derivatives satisfying \cref{eq:neutrality_constraint} is
\begin{equation}
{}^{\Rfrm}\bmq
={}^{\Rfrm}\bmd
+\frac{\bmb}{\bmb\trans\bmb}
\bmc\trans{}^{\Rfrm}\bmPhi
+\mathbf N_{\bmb}\bmeta,\quad\vec b\ne\vec 0,
\label{eq:q_general}
\end{equation}
where $\bmeta\in\mathbb R^3$ is an arbitrary vector with acceleration units, referred to as the \emph{gauge-shaping vector}. Only its projection onto $\kernel(\bmb\trans)$ affects the gauge equation; it therefore represents two effective functional degrees of freedom. The simplest implementation is setting $\bmeta=\bmzero$. Another possibility is to choose a gauge-damping law of the form $\bmeta =-k_{\phi}{}^{\Rfrm}\bmPhi,\,k_{\phi}>0$. The implications of the different choices of $\bmeta$ are discussed in the Appendix.
The associated gauge-state equation is obtained by combining \cref{eq:q_general} with \cref{eq:q_rsw_def}. 


\subsection{Control Law and Closed-Loop Stability}

With \cref{eq:neutrality_constraint}, the Lyapunov function derivative reduces to
\begin{equation}
\dot V=\bmb\trans{}^{\Rfrm}\bmu.
\end{equation}
Choose
\begin{equation}
{}^{\Rfrm}\bmu=-\mathbf K\bmb,
\qquad \mathbf K=\mathbf K\trans\succ\mathbf0.
\label{eq:goe_controller}
\end{equation}
It follows that
\begin{equation}
\dot V=-\bmb\trans\mathbf K\bmb\le0.
\label{eq:Vdot_goe}
\end{equation}
Thus, on every time interval over which $\bmb\ne\bmzero$, the exact gauge law \eqref{eq:q_general} and controller \eqref{eq:goe_controller} satisfy $\dot V=-\bmb\trans\mathbf K\bmb<0$ and the controlled subset of GOE, $\vec x$, asymptotically converges to $\vec x_d$. Paralleling the arguments of Ref.~\citep{Gurfil2007LowThrust},
every compact sublevel set of $V$ that is wholly contained in a regular forward-invariant domain, is itself forward invariant.

This argument alone must not be confused with a complete equilibrium proof for the augmented state, because \cref{eq:q_general} is undefined at $\bmb=\bmzero$ unless a compatible continuation is supplied. Let $\mathcal M_d$ denote a compatible invariant target manifold contained in $\{\bme=\bmzero\}$; it may include a bounded or periodic gauge state and the orbital phase. If the gauge law admits a bounded continuous extension in a neighborhood of $\mathcal M_d$, preserves $\mathcal M_d$, and $V$ is positive definite with respect to that manifold, then \cref{eq:Vdot_goe} establishes Lyapunov stability of $\mathcal M_d$. Asymptotic convergence additionally requires that the largest invariant subset of $\{\bmb=\bmzero\}$ in the considered domain be $\mathcal M_d$. Equivalently, a useful condition is that if $\bmb(t)\equiv\bmzero$ along a complete closed-loop trajectory then $\bme(t)\equiv\bmzero$.

For a periodic orbital phase, one may augment the phase to make the system autonomous and apply LaSalle's invariance principle \citep{LaSalle1960}. The corresponding argument is closely related to the accessibility and invariance analysis used for central-field low-thrust element feedback \citep{Gurfil2003Control,Gurfil2007LowThrust} and to the Jurdjevic--Quinn damping construction \citep{JurdjevicQuinn1978}, which showed that any submatrix $\vec G$ is nonsingular away from $f=0,\,\pi$ and $\theta = \pi/2,\,3\pi/2$, thus yielding asymptotic stability ($\dot f\ne 0$ at the singularities). 

%


A numerically convenient implementation replaces \cref{eq:q_general} by
\begin{equation}
{}^{\Rfrm}\bmq_{\varepsilon}
={}^{\Rfrm}\bmd
+\frac{\bmb}{\bmb\trans\bmb+\varepsilon_\Phi^2}
\bmc\trans{}^{\Rfrm}\bmPhi+\mathbf N_{\bmb}\bmeta,
\qquad \varepsilon_\Phi>0.
\label{eq:gauge_boundary}
\end{equation}
The singularity is removed, but exact asymptotic stability is lost. Observing that $\vec b{\trans}\vec N_b=\vec 0{\trans}$ and substituting \cref{eq:gauge_boundary} into \cref{eq:Vdot_pre} gives
\begin{equation}
\dot V
=-\bmb\trans\mathbf K\bmb
+\frac{\varepsilon_\Phi^2}{\bmb\trans\bmb+\varepsilon_\Phi^2}
\bmc\trans{}^{\Rfrm}\bmPhi.
\label{eq:Vdot_boundary}
\end{equation}
If the residual term is bounded, the usual conclusion is practical stability or ultimate boundedness \citep{Shahid2014}. Therefore, convergence analysis should distinguish the exact law \eqref{eq:q_general} from its regularized implementation \eqref{eq:gauge_boundary}. We note that the quantity governing numerical stiffness is not merely $\bmb\trans\bmb$, but
\begin{equation}
\frac{\abs{\bmc\trans{}^{\Rfrm}\bmPhi}}{\norm{\bmb}}.
\label{eq:gauge_condition_metric}
\end{equation}
A simulation can encounter a gauge-rate amplification while $\bmb\trans\bmb$ is still nonzero. Monitoring \cref{eq:gauge_condition_metric}, together with $\norm{\bmb}$ and $\abs{\bmc\trans\bmPhi}$, is thus recommended.

\subsection{Calculating the Target State}
\label{sec:calibration}
The orbital transfer target elements are naturally specified using osculating elements (or their mean counterparts), whereas the control law uses gauged elements. As noted in \cref{sec:element_transform}, ${\bmalpha}_{\mathrm{osc}}\ne{\bmalpha}$, with a known order-of-magnitude of differences determined by \cref{{eq:element_order}}.

Starting from a set of desired target osculating elements, the corresponding set of target GOEs can be obtained using a simple correction procedure as follows. 
Define the asymptotic one-orbit mean bias for the controlled subset by
\begin{equation}
\Delta\avg{\bmx}(\bmx_d)
=\frac{1}{T_d}\int_{t_s}^{t_s+T_d}
\left[\bmx_{\mathrm{osc}}(t)-\bmx(t)\right]\mathrm{d}t,
\label{eq:mean_bias}
\end{equation}
where $t_s$ is selected after the control transient and $T_d$ is the target-orbit period. The first-order target transformation is
\begin{equation}
\bmx_{d}^{\mathrm{GOE}}
=\bmx_{d,\mathrm{osc}}
-\Delta\avg{\bmx}(\bmx_{d,\mathrm{osc}}).
\label{eq:target_transform}
\end{equation}
This procedure can be repeated if needed. A simple calibration algorithm is, therefore:
\begin{enumerate}[label=\arabic*.,leftmargin=2em]
\item Set the provisional GOE target equal to the desired osculating target.
\item Run one controlled simulation until the transient has decayed.
\item Reconstruct $\bmx_{\mathrm{osc}}(t)$ from the GOE state and gauge using \cref{eq:exact_osc_from_goe}.
\item Compute the one-orbit mean difference \eqref{eq:mean_bias}.
\item Update the GOE target using \cref{eq:target_transform} and rerun the transfer.
\item If required, iterate
\begin{equation}
\bmx_d^{(k+1)}=\bmx_d^{(k)}+
\left[\bmx_{d,\mathrm{osc}}-\avg{\bmx}_{\mathrm{osc}}^{(k)}\right].
\label{eq:fixed_point_target}
\end{equation}
\end{enumerate}
The procedure is numerical. Alternatively, an analytical first-order transformation can be obtained by solving the periodic target-orbit gauge equation and averaging \cref{eq:first_order_element_transform_rsw}.

\subsection{Complete State-Space Realization}\label{sec:full_state}

For an RSW-component implementation, define
\begin{equation}
\vec z=
\begin{bmatrix}
\bmalpha\trans & ({}^{\Rfrm}\bmPhi)\trans & E
\end{bmatrix}\trans,
\end{equation}
and choose the gauge-shaping vector $\vec\eta$. At each integration call, the right-hand side is evaluated in the following order:
\begin{align}
\bme&=\mathbf S\bmalpha-\bmx_d,\\
\bmb&=(\mathbf S\mathbf A^{\Rfrm})\trans\mathbf P\bme,\\
\bmc&=(\mathbf S\mathbf B^{\Rfrm})\trans\mathbf P\bme,\\
{}^{\Rfrm}\bmu&=-\mathbf K\bmb,\\
{}^{\Rfrm}\bmq&={}^{\Rfrm}\bmd+
\frac{\bmb}{\bmb\trans\bmb+\varepsilon_\Phi^2}
\bmc\trans{}^{\Rfrm}\bmPhi+\mathbf N_{\bmb}\bmeta,\\
\dot{\bmalpha}&=\mathbf A^{\Rfrm}
({}^{\Rfrm}\bmd+{}^{\Rfrm}\bmu-{}^{\Rfrm}\bmq)
+\left(\mathbf B^{\Rfrm}\right){}^{\Rfrm}\bmPhi,\\
{}^{\Rfrm}\dot{\bmPhi}
&={}^{\Rfrm}\bmq-{}^{\Rfrm}\vec\omega_{\Rfrm/\Ifrm}
\times{}^{\Rfrm}\bmPhi\label{eq:transport2}\\
\dot E&=\frac{n+(t-t_0)\dot n+\dot\lambda+\dot e\sin E}{1-e\cos E}.
\label{eq:full_augmented_dynamics}
\end{align}
If the control is performed in inertial instead of RSW coordinates, propagating $\bmPhi$ instead of its RSW components produces an equivalent implementation and removes only the transport operation in \cref{eq:transport2}. In addition, after a single run is complete, \cref{eq:target_transform} should be used to calibrate the target GOE state.

\section{Numerical Demonstration}\label{sec:simulations}

In this section, we will implement an orbital transfer problem under the $J_2$ perturbation, and compare the performance of the proposed GOE-based feedback controller to a baseline feedback controller that utilizes osculating orbital elements. The effect of choosing different forms of the gauge-shaping vector $\vec\eta$ will be investigated. The simulation parameters are given in  \cref{tab:sim_parameters}, representing a low Earth orbit raising and circularization scenario similar to previously-studied low-thrust orbital transfer problems \citep{PushkovEtAl2025}. 

%


\subsection{Simulation Models}
\label{sec:sim_models}
The numerical experiments specialize the general construction to control of the momenta elements only,
\begin{equation}
\bmx=\begin{bmatrix}a&e&i\end{bmatrix}\trans,
\qquad
\mathbf S=\begin{bmatrix}\mathbf I_3&\mathbf0_{3\times3}\end{bmatrix},
\end{equation}
under the $J_2$ perturbation, which is the most dominant perturbing acceleration in low Earth orbits. Resolved in the RSW frame, it becomes
\begin{equation}
{}^{\Rfrm}\bmd_{J_2}=
\begin{bmatrix}d_R&d_S&d_W\end{bmatrix}\trans,
\label{eq:dJ2}
\end{equation}
where
\begin{subequations}\label{eq:J2_RSW}
\begin{align}
d_R&=-\frac{3}{2}J_2\frac{\mu R_E^2}{r^4}
\left(1-3\sin^2i\sin^2\theta\right),\\
d_S&=-3J_2\frac{\mu R_E^2}{r^4}
\sin^2i\sin \theta\cos \theta,\\
d_W&=-\frac{3}{2}J_2\frac{\mu R_E^2}{r^4}
\sin(2i)\sin \theta.
\end{align}
\end{subequations}
and $R_E$ denotes the mean equatorial radius of the Earth. The perturbation is conservative, and its first-order mean dynamics are dominated by angular precession and rotation, while the mean $a,e,i$ remain constant to first order in the classical $J_2$ problem \citep{Brouwer1959,Gurfil2004J2}.

We note that the \(J_2\) model is fundamentally not an orbital-element model; it is a Cartesian physical acceleration depending only on position. Therefore, the elements \(i,\omega,f\) appearing in \cref{eq:J2_RSW} can be taken as the current GOEs. Equation \eqref{eq:J2_RSW} retains the conventional \(J_2\) functional form because it results from projecting the Cartesian \(J_2\) acceleration onto the RSW frame associated with the current conic; osculation is not required for this geometric projection.

The baseline controller developed for performance comparison with the GOE-based controller utilizes a control Lyapunov function defined over the standard osculating elements. It utilizes a known upper bound on the $J_2$ perturbing acceleration, $\norm{\bmd_{J_2}}\le\bar d_{J_2}$, and, in this sense, is a robust Lyapunov controller \citep{CorlessLeitmann1981}. For the osculating elements, $\bmPhi\equiv\bmzero$. The controlled-element dynamics are
\begin{equation}
\dot{\bmx}_{\mathrm{osc}}
=\mathbf G_{\mathrm{osc}}
\left({}^{\Rfrm}\bmd_{J_2}+{}^{\Rfrm}\bmu_r\right),
\label{eq:osc_selected}
\end{equation}
where $\mathbf G_{\mathrm{osc}}=\mathbf S\mathbf A^{\Rfrm}(\bmalpha_{\mathrm{osc}})$. With
\begin{equation}
V_r=\frac12\bme_r\trans\mathbf P\bme_r,
\qquad
\bme_r=\bmx_{\mathrm{osc}}-\bmx_{d,\mathrm{osc}},
\end{equation}
define
\begin{equation}
\bmb_r=\mathbf G_{\mathrm{osc}}\trans\mathbf P\bme_r.
\end{equation}
Then
\begin{equation}
\dot V_r=\bmb_r\trans
({}^{\Rfrm}\bmd_{J_2}+{}^{\Rfrm}\bmu_r).
\end{equation}
The ideal robust control law is
\begin{equation}
{}^{\Rfrm}\bmu_r
=-\mathbf K_r\bmb_r
-\bar d_{J_2}(r)\frac{\bmb_r}{\norm{\bmb_r}},
\qquad \bmb_r\ne\bmzero,
\label{eq:robust_ideal}
\end{equation}
where $\mathbf K_r=\mathbf K_r\trans\succ\mathbf0$. 
Taking the Euclidean norm of \cref{eq:J2_RSW} yields
\begin{equation}
\norm{\bmd_{J_2}}
\le\bar d_{J_2}(r)
\triangleq3J_2\frac{\mu R_E^2}{r^4}.
\label{eq:J2_global_bound}
\end{equation}
If $r\ge r_{\min}$ is known, a constant bound follows:
\begin{equation}
\bar d_{J_2}^{\max}=3J_2\frac{\mu R_E^2}{r_{\min}^4}.
\end{equation}
If the inclination is known and nearly fixed, $\zeta\le\sin^2i$, and a tighter bound is
\begin{equation}
\bar d_{J_2}(r,i)=
\frac{3}{2}J_2\frac{\mu R_E^2}{r^4}
\max\left\{1,
\sqrt{1-2\sin^2i+5\sin^4i}\right\}.
\label{eq:J2_inclination_bound}
\end{equation}
%
By the Cauchy-Schwarz inequality and \cref{eq:J2_global_bound},
\begin{equation}
\dot V_r
\le-\bmb_r\trans\mathbf K_r\bmb_r.
\label{eq:robust_Vdot}
\end{equation}
The control law \eqref{eq:robust_ideal} is non-smooth at $\bmb_r=\bmzero$. The implemented boundary-layer approximation is
\begin{equation}
{}^{\Rfrm}\bmu_r
=-\mathbf K_r\bmb_r
-\bar d_{J_2}(r)
\frac{\bmb_r}{\max(\norm{\bmb_r},\varepsilon_r)}.
\label{eq:robust_boundary}
\end{equation}
Outside the boundary layer, \cref{eq:robust_Vdot} remains valid. Inside it, writing $\rho=\norm{\bmb_r}$ and $k_r=\lambda_{\min}(\mathbf K_r)$,
\begin{equation}
\dot V_r
\le-
\left(k_r+\frac{\bar d_{J_2}}{\varepsilon_r}\right)\rho^2
+\bar d_{J_2}\rho.
\label{eq:robust_inside}
\end{equation}
Thus, the smooth implementation guarantees decrease outside the ultimate set characterized approximately by
\begin{equation}
\rho\le
\frac{\bar d_{J_2}}
{k_r+\bar d_{J_2}/\varepsilon_r}
<\varepsilon_r.
\label{eq:ultimate_bound}
\end{equation}
The boundary layer prevents numerical chattering but changes exact asymptotic disturbance rejection into practical stabilization.


Both the GOE controller and the robust osculating baseline use the same element scaling $\mathbf P$, but their damping gains $\mathbf K$ and $\mathbf K_r$, respectively, are independently tunable. Their values are listed in \cref{tab:sim_parameters}.

\begin{table}[tbhp!]
\centering
\caption{Simulation parameters}
\label{tab:sim_parameters}
\begin{tabular}{lll}
\toprule
Quantity & Value & Comment\\
\midrule
$\mu$ & $3.986004\times10^5\ \mathrm{km^3/s^2}$ & Earth gravitational parameter\\
$R_E$ & $6378.14\ \mathrm{km}$ & equatorial radius\\
$J_2$ & $1082\times10^{-6}$ & second zonal harmonic\\
$a_0$ & $6778\ \mathrm{km}$ & initial semimajor axis\\
$e_0$ & $0.01$ & initial eccentricity\\
$i_0$ & $40\ \mathrm{deg}$ & initial inclination\\
$\Omega_0$ & $20\ \mathrm{deg}$ & initial node\\
$\omega_0$ & $40\ \mathrm{deg}$ & initial argument of periapsis\\
$a_{d,\mathrm{osc}}$ & $7178\ \mathrm{km}$ & target semimajor axis\\
$e_{d,\mathrm{osc}}$ & $0.001$ & target eccentricity\\
$i_{d,\mathrm{osc}}$ & $40\ \mathrm{deg}$ & target inclination\\
${}^{\Rfrm}\bmPhi(0)$ &$[0,0,0]^T \mathrm{km/s}$ & initial gauge velocity\\
$\mathbf P$ & $\diag(1,10^8,2\times10^5)$ & $a,e,i$ error scaling\\
$\mathbf K$ & $ 1.8182\times10^{-12}\,\mathbf{I}_3$& GOE controller gain\\
$\mathbf K_r$ & $1.8182\times10^{-15}\,\mathbf{I}_3$ & robust controller gain\\
$\varepsilon_\Phi$ & $0$ & gauge boundary layer\\
$\varepsilon_r$ & $\max(10^{-4}\norm{\bmb_r(0)},10^{-12})$ & robust boundary layer\\
$\vec\eta$ & $\vec0,\,-k_{\phi}{}^{\Rfrm}\vec\Phi$ & gauge-shaping vector \\
$k_{\phi}$ &$10^{-3}\,\mathrm{s}^{-1}$ & gauge-shaping gain\\
\bottomrule
\end{tabular}
\end{table}
\subsection{Gauge-Invariance Illustration}
\begin{figure}[htbp!]
\centering
\includegraphics[width=.6\textwidth]{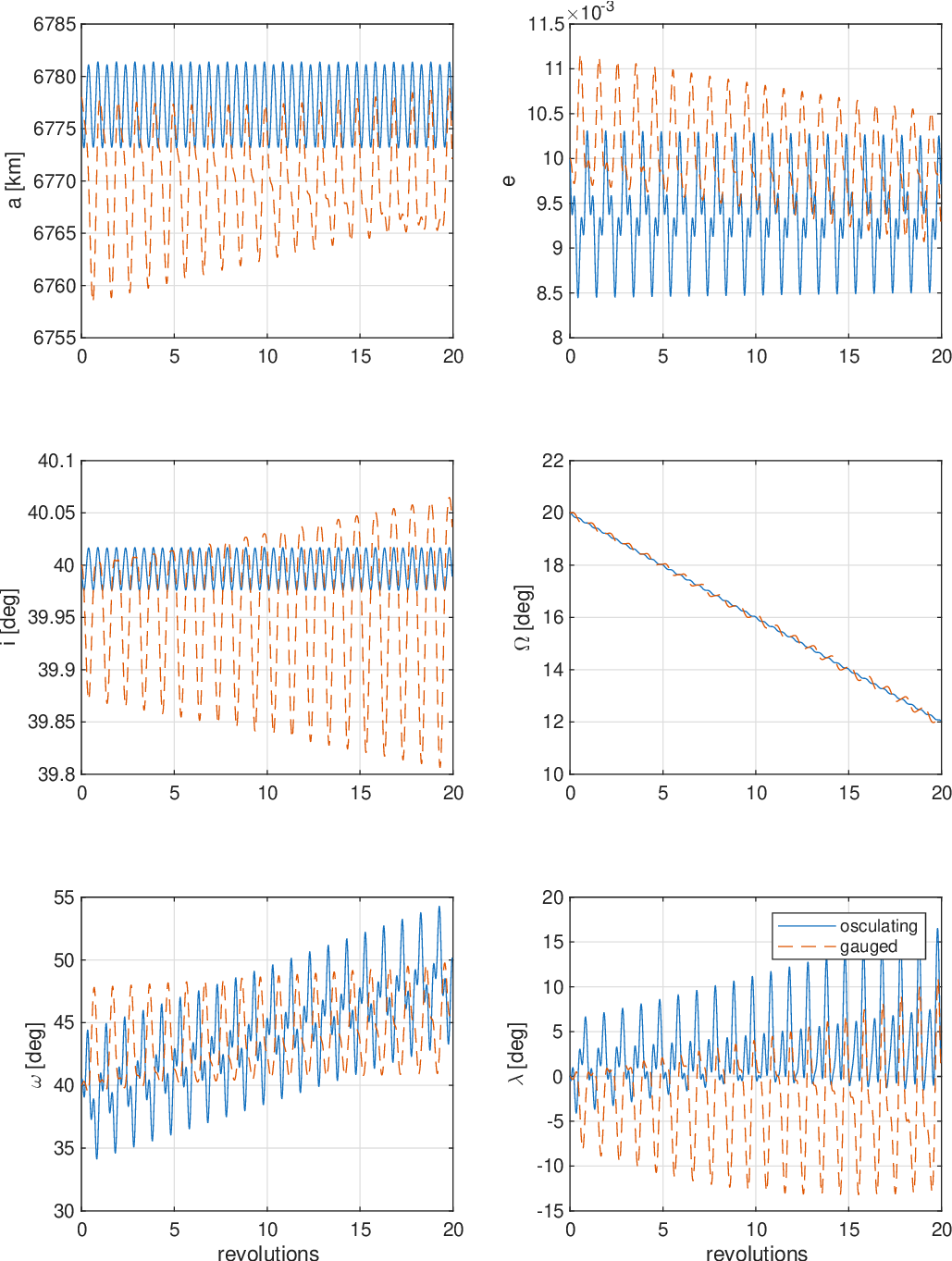}
\caption{Uncontrolled $J_2$ propagation: osculating and gauged classical elements}
\label{fig:elements_nocontrol}
\end{figure}

\begin{figure}[htbp!]
\centering
\includegraphics[width=.6\textwidth]{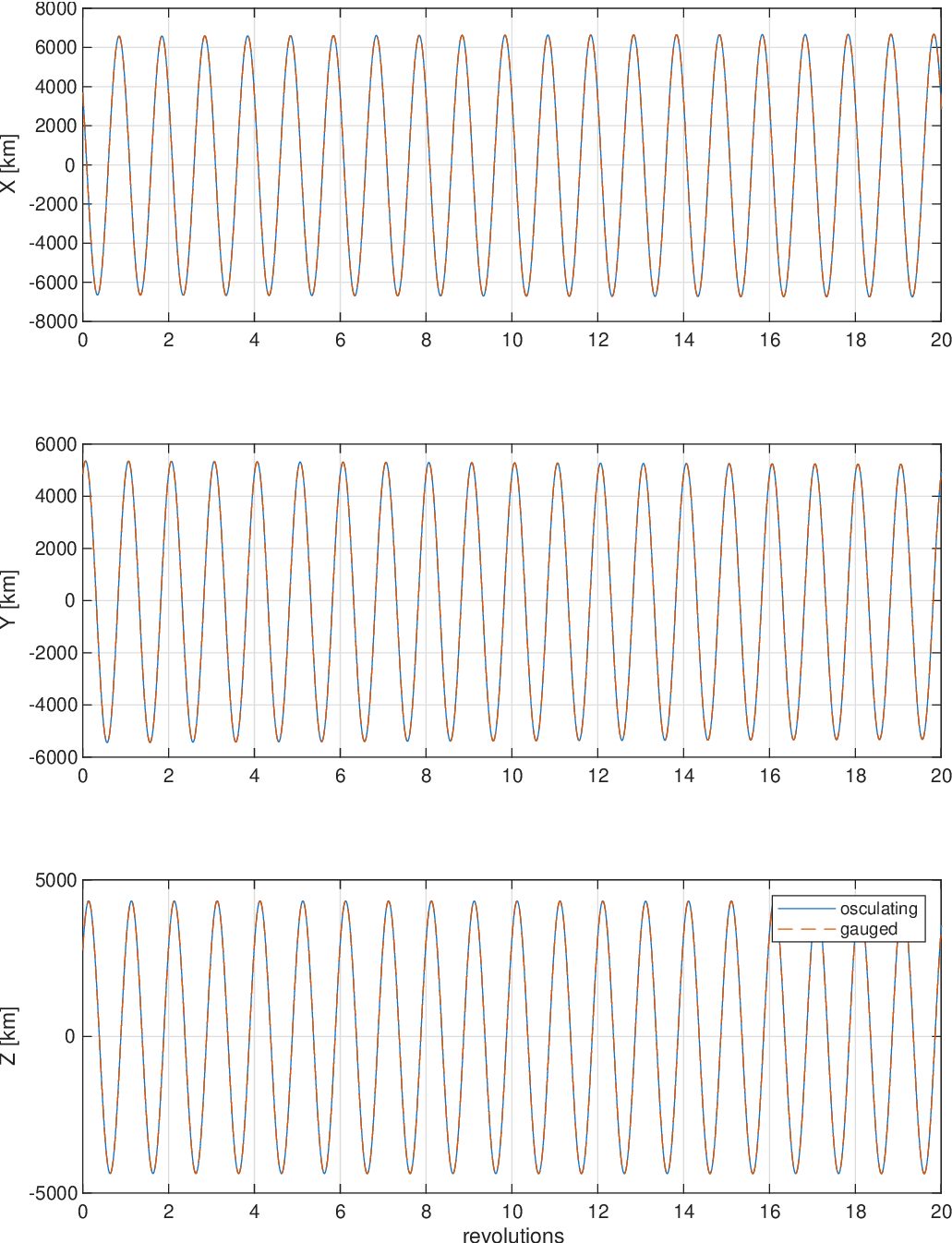}
\caption{Uncontrolled $J_2$ propagation: Cartesian inertial position components}
\label{fig:position_nocontrol}
\end{figure}

The first case is a sanity check, illustrating the gauge-invariance of the $J_2$-perturbed trajectory without control inputs, $\vec u \equiv \vec 0$. Because the choice of the gauge velocity is arbitrary, we may conveniently choose
\begin{equation}
{}^{\Rfrm}\bmq={}^{\Rfrm}\bmd_{J_2}.
\label{eq:sanity_q}
\end{equation}
where ${}^{\Rfrm}\bmd_{J_2}$ is given in \cref{eq:dJ2}. The GOE equations reduce to
\begin{equation}
\dot{\bmalpha}=\left(\mathbf B^{\Rfrm}\right){}^{\Rfrm}\bmPhi,
\end{equation}
while the gauge components evolve according to
\begin{equation}
{}^{\Rfrm}\dot{\bmPhi}
={}^{\Rfrm}\bmd_{J_2}
-{}^{\Rfrm}\vec\omega_{\Rfrm/\Ifrm}
\times{}^{\Rfrm}\bmPhi.
\end{equation}
The GOEs may differ markedly from their osculating counterparts, but the reconstructed physical positions must coincide:
\begin{equation}
\vec f(t,\bmalpha)=\vec f(t,\bmalpha_{\mathrm{osc}}).
\end{equation}
This is exactly the result shown in Figs.~\ref{fig:elements_nocontrol} and \ref{fig:position_nocontrol}. Figure \ref{fig:elements_nocontrol} compares the classical osculating elements to the GOEs for 20 orbital periods under the $J_2$ perturbation only, and Fig.~\ref{fig:position_nocontrol} depicts the inertial position components ($\vec r =[X \,Y \,Z]\trans$). Whereas the elements develop different time histories, the physical position components are identical, as expected by the gauge symmetry of the variational equations.

%

\subsection{GOE-Controlled Transfer}

The GOE controller is evaluated from \cref{eq:goe_controller}, initially with $\bmeta=\bmzero$ in \cref{eq:q_general}, using the parameters given in \cref{tab:sim_parameters} (the effect of a different choice of $\bmeta$ will be investigated in the next subsection). The propagated $a,e,i$ are non-osculating. To assess physical performance, the osculating elements of the same controlled trajectory are reconstructed at every output point using \cref{eq:exact_osc_from_goe}. In particular, the Keplerian position and velocity associated with the GOEs are formed, the RSW gauge vector is rotated into the inertial frame, and the physical velocity $\vec v
=\vec g+\bmPhi$ is passed to the standard Cartesian-to-classical-element transformation.

\begin{figure}[htbp!]
    \centering
    \begin{subfigure}[b]{0.49\textwidth}
        \centering
        \includegraphics[width=\linewidth]{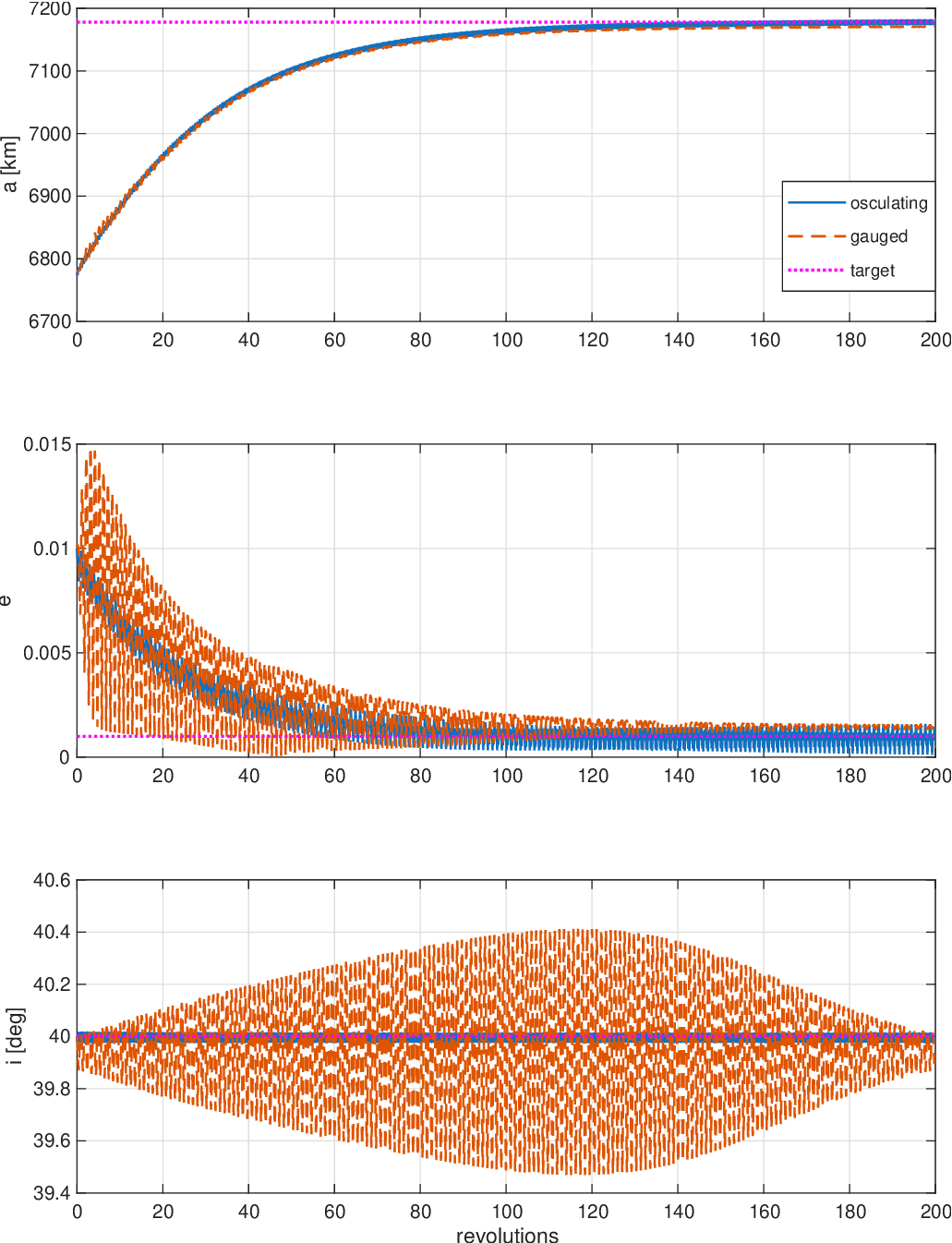}
        \caption{Complete run}
        \label{fig:goe_controlled}
    \end{subfigure}
    \begin{subfigure}[b]{0.49\textwidth}
        \centering
        \includegraphics[width=\linewidth]{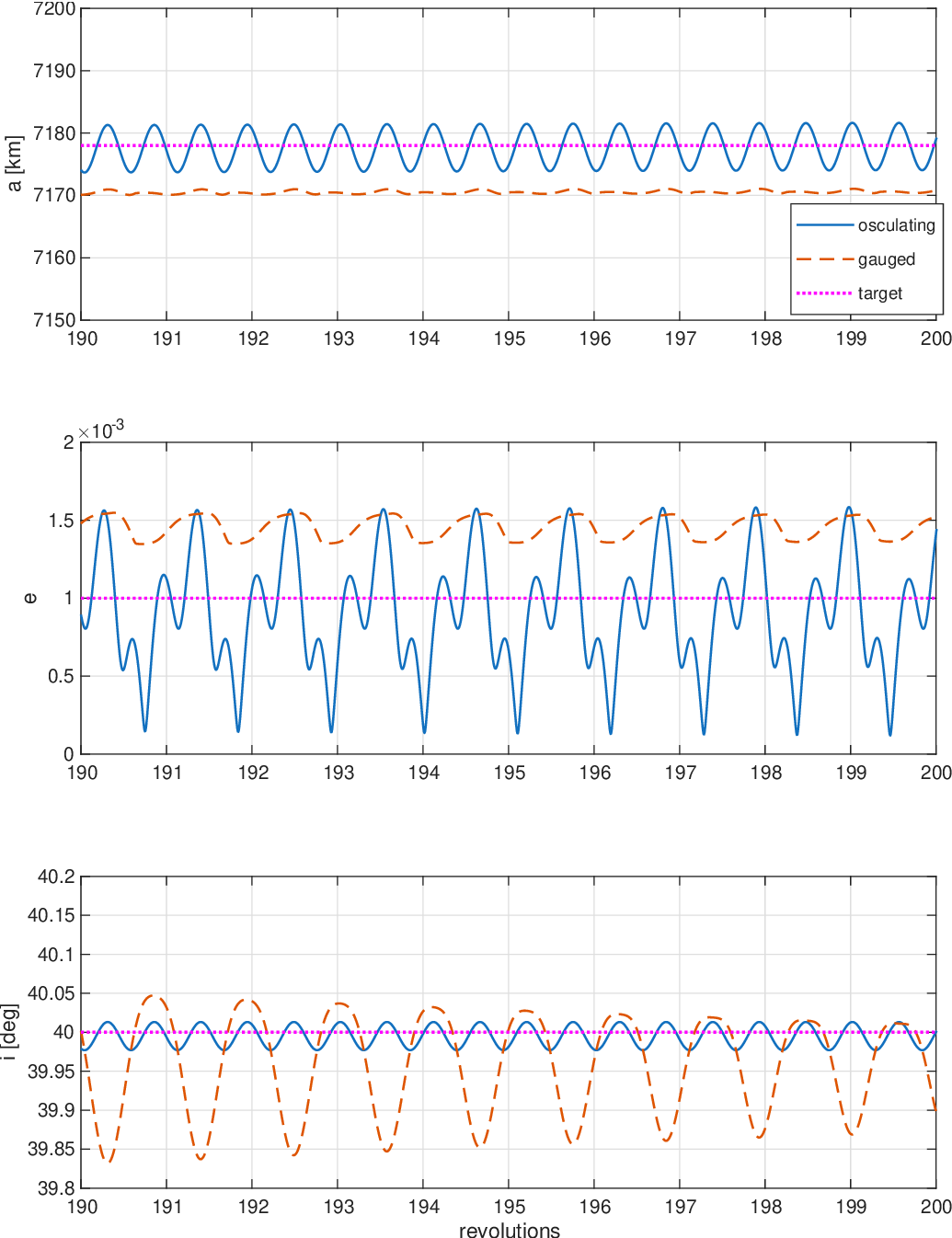}
        \caption{Magnified view}
        \label{fig:goe_controlled_zoom}
    \end{subfigure}
    \caption{Controlled semimajor axis, eccentricity, and inclination}
    \label{fig:main-cluster}
\end{figure}

Figure \ref{fig:goe_controlled} depicts the controlled gauged and osculating semimajor axis, eccentricity, and inclination, as well as the designated target values, expressed in osculating elements (as listed in \cref{tab:sim_parameters}). The calibration procedure described in \cref{sec:calibration} was used to obtain the corresponding target elements for the GOEs. Figure \ref{fig:goe_controlled_zoom} shows a magnified view of the osculating elements after convergence. The small periodic oscillations about the equilibrium result from \cref{eq:gauge_condition_metric}: The $\vec\eta=\vec 0$ gauge law contains a $0/0$ indeterminacy. Even though an explicit boundary layer was not used in the present simulation, the vector field is non-Lipschitz and does not possess a unique continuous value at the desired state. This does not affect practical design, as the elements do reach a small neighborhood of the target states, and mean elements can be used as a design goal instead the osculating elements. A different choice of $\vec\eta$ can alleviate this effect, as discussed in the Appendix and shown in the next subsection. It is also noted that the osculating elements oscillate less than their gauged counterparts.

\begin{figure}[htbp!]
\centering
\includegraphics[width=.6\textwidth]{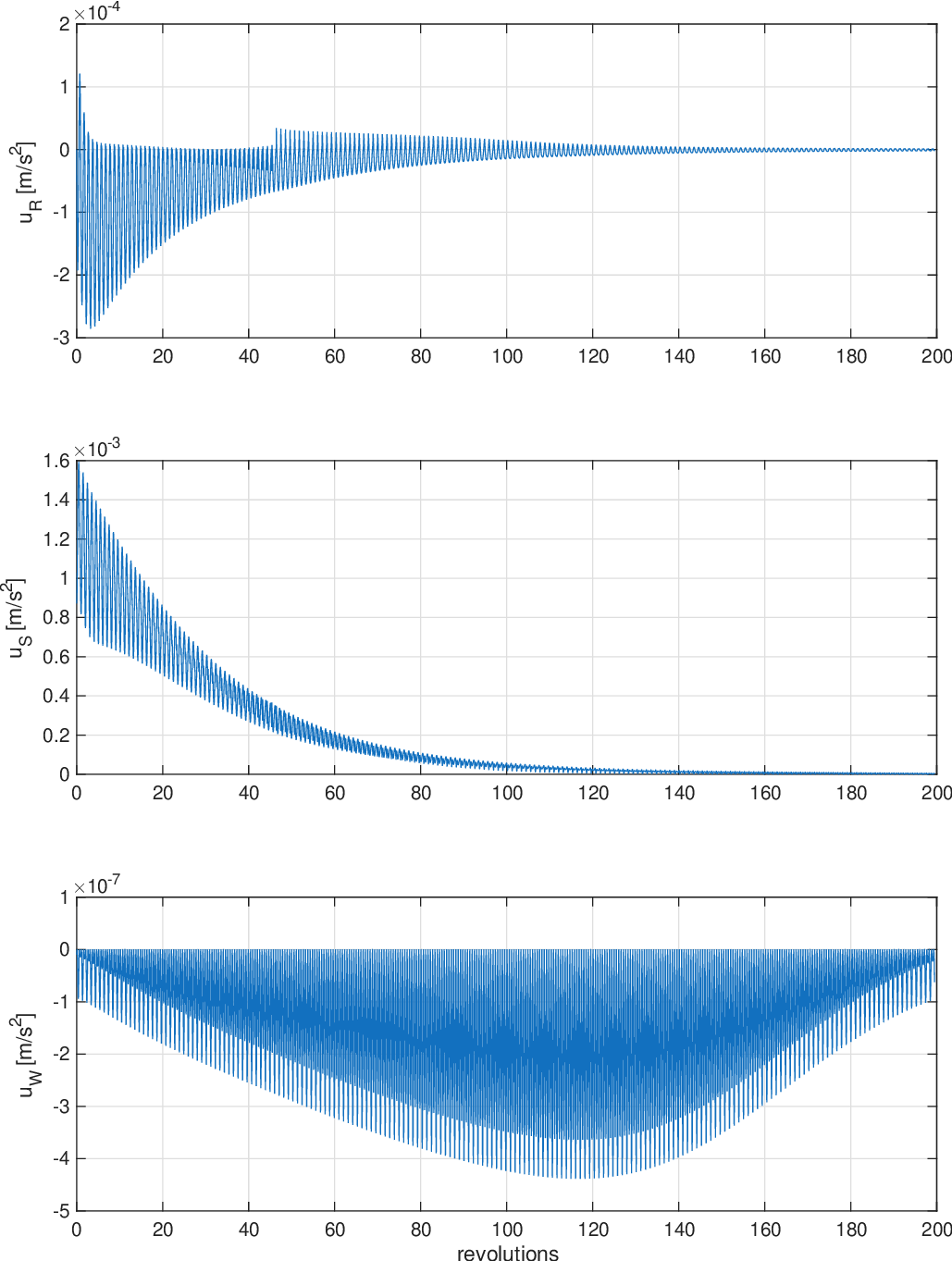}
\caption{Control acceleration components in the RSW frame}
\label{fig:controls}
\end{figure}

\begin{figure}[htbp!]
\centering
\includegraphics[width=.6\textwidth]{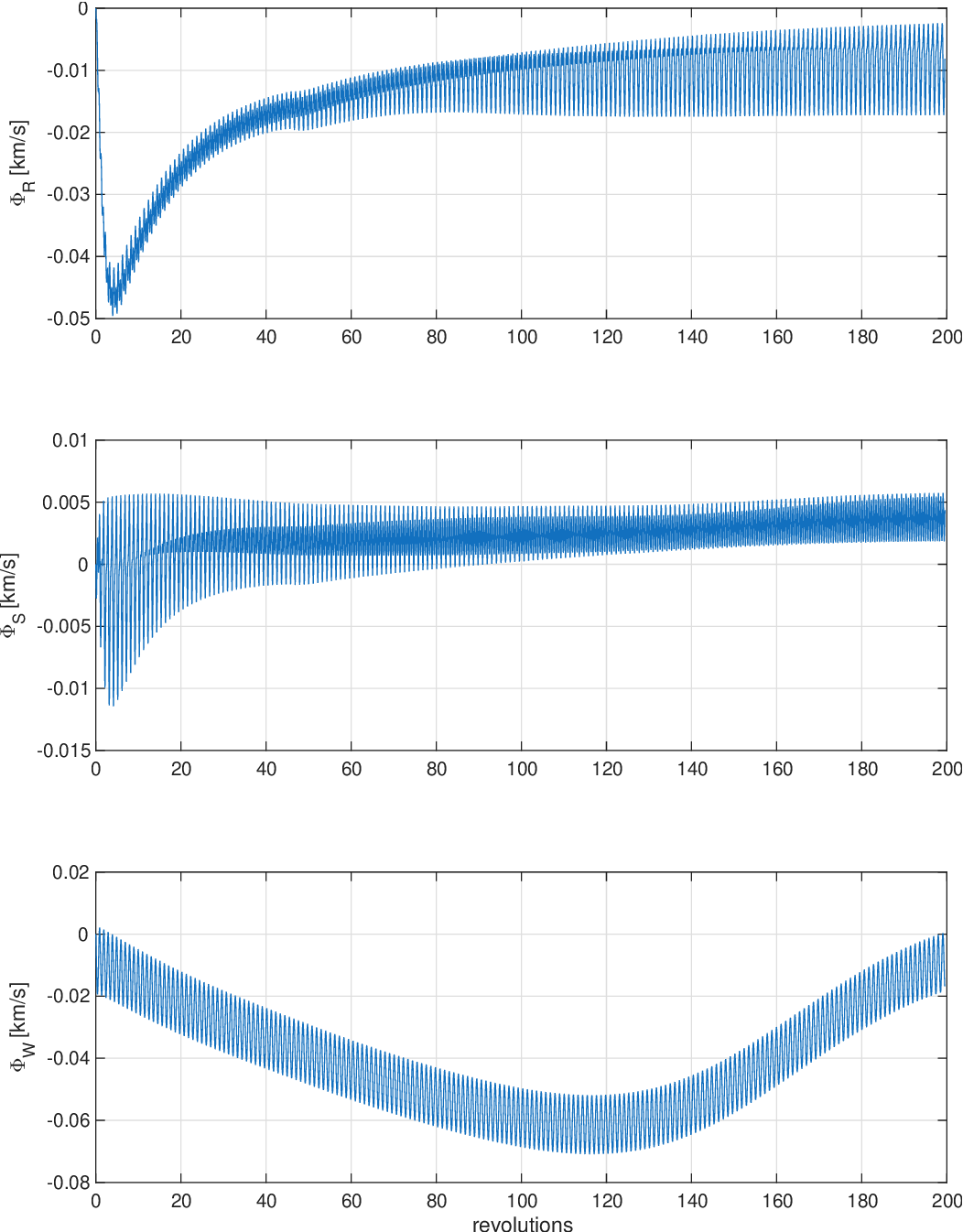}
\caption{Gauge velocity components in the RSW frame}
\label{fig:gauge}
\end{figure}

Both $\mathbf P$ and $\mathbf K$ were chosen so as to force the total control acceleration $\|\vec u\|$ below $1.6\times 10^{-3}\,\mathrm{m}/\mathrm{s}^2$, which represents the maximum thrust acceleration of a typical electric propulsion system \citep{PushkovEtAl2025}. This constraint results in convergence after about 200 orbital periods, which are about 13 days, resulting in a total $\Delta V$ of $219$\,m/s, which compares favorably with other low-thrust orbital transfer laws \citep{PushkovEtAl2025}. The control accelerations in the RSW frame are depicted in \cref{fig:controls}, and the corresponding gauge velocity components are shown in \cref{fig:gauge}.


\subsection{Effect of the Gauge-Shaping Vector}
In the previous subsection, the gauge-shaping vector was chosen as $\vec\eta=\vec 0$. We will compare that choice to $\vec\eta=-k_{\phi}{}^{\Rfrm}\vec\Phi$, with $k_{\phi}=10^{-3}\,\mathrm{s}^{-1}$, which is expected to suppress oscillations, as discussed in the Appendix. Figure \ref{fig:eta} shows the time evolution of the GOEs $a,\,e,\,i$ for the two gauge-shaping vectors examined. As expected, setting $\vec\eta=-k_{\phi}{}^{\Rfrm}\vec\Phi$ reduces gauged-element oscillations and improves convergence; the elements $a$ and $e$ converge after 137 orbital periods, about $9$ days, with $\Delta V=215$\,m/s.
\begin{figure}[htbp!]
\centering
\includegraphics[width=.6\textwidth]{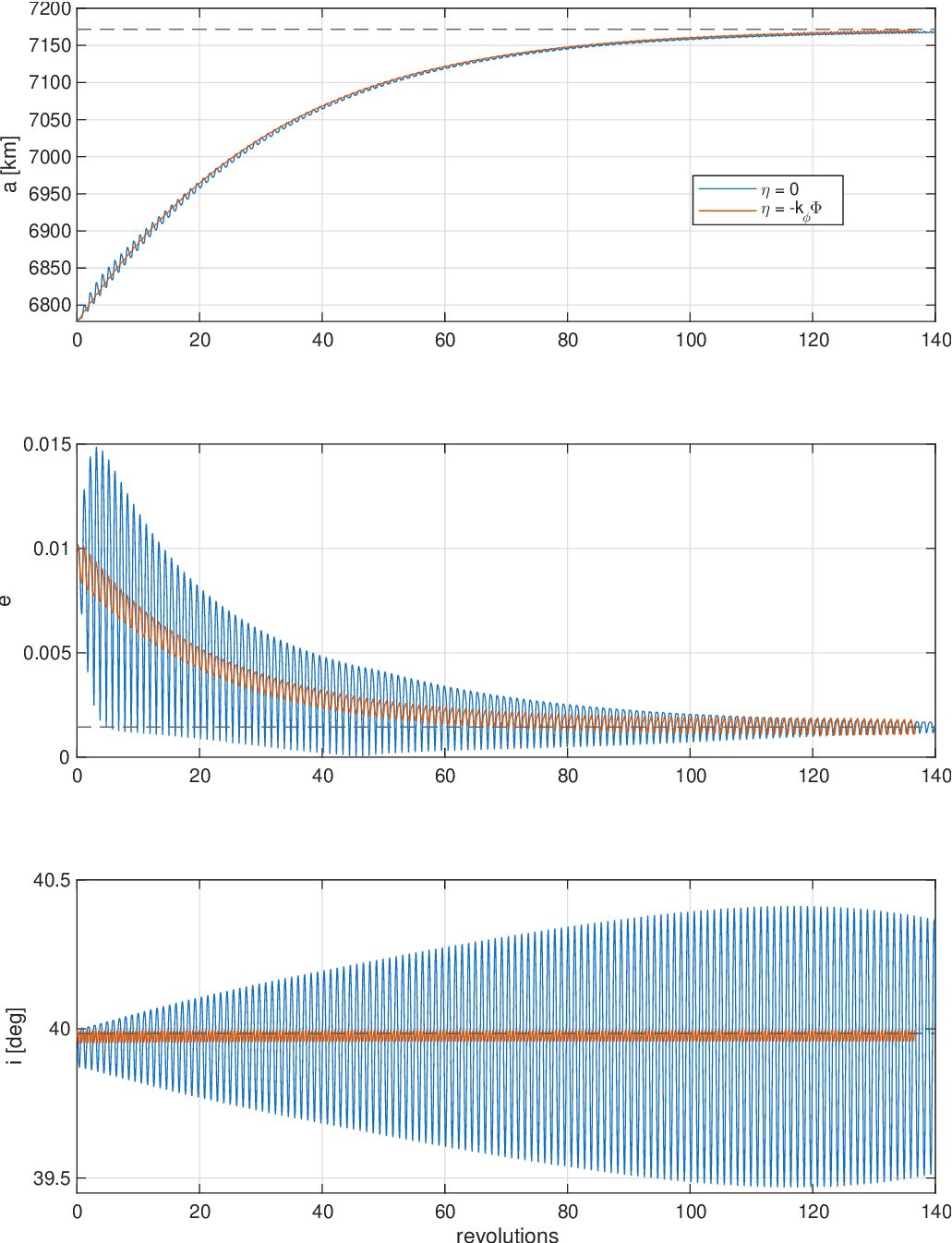}
\caption{Comparison of the non-osculating GOE convergence for $\vec\eta=\vec 0$ and $\vec\eta=-k_{\phi}{}^{\Rfrm}\vec\Phi$, $k_{\phi}=10^{-3}\,\mathrm{s}^{-1}$}
\label{fig:eta}
\end{figure}

\subsection{Osculating Elements-Based Transfer}\label{sec:gain_insensitivity}

\begin{figure}[htbp!]
    \centering
    \begin{subfigure}[b]{0.49\textwidth}
        \centering
        \includegraphics[width=\linewidth]{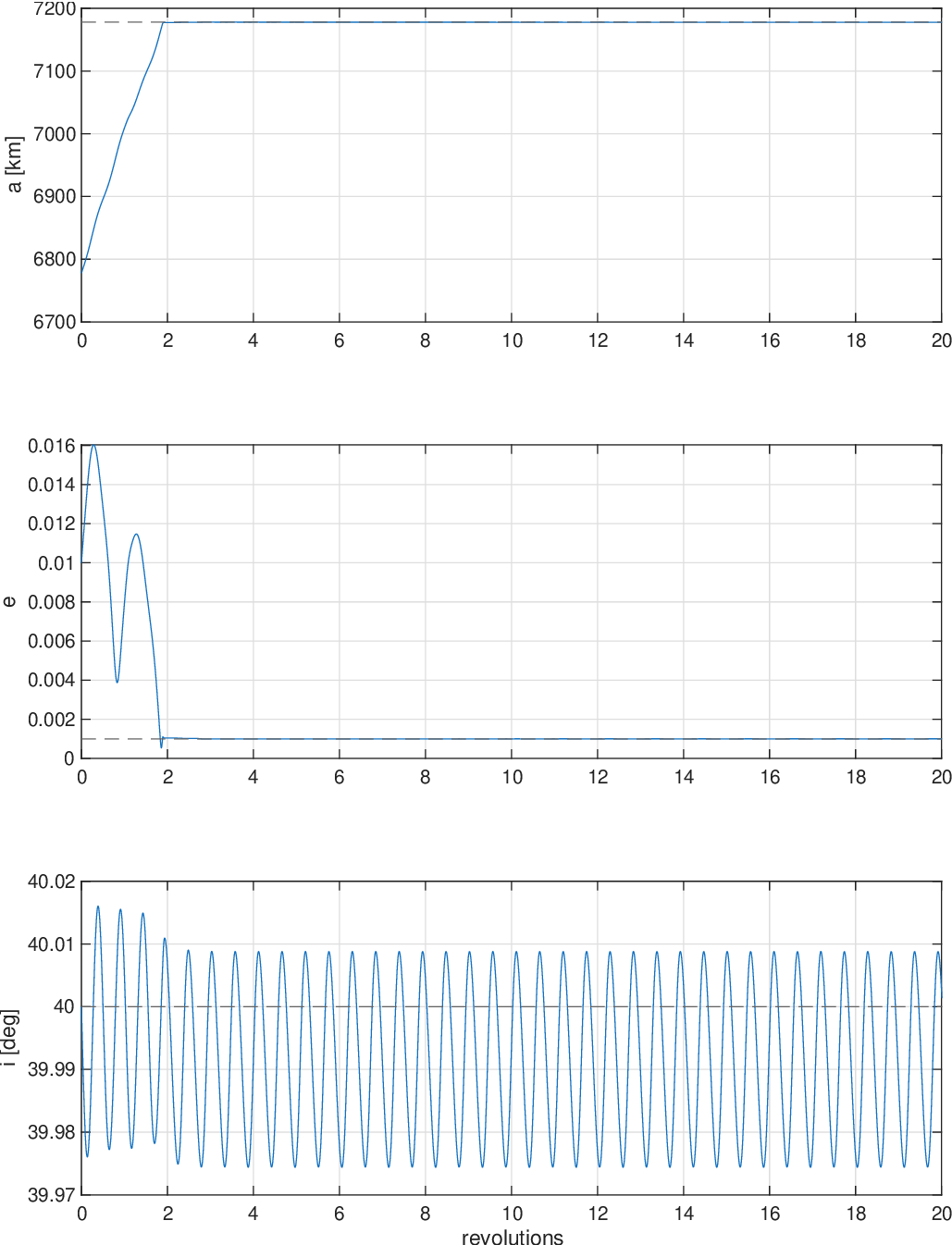}
        \caption{Osculating orbital elements}
        \label{fig:robust1}
    \end{subfigure}
    \begin{subfigure}[b]{0.49\textwidth}
        \centering
        \includegraphics[width=\linewidth]{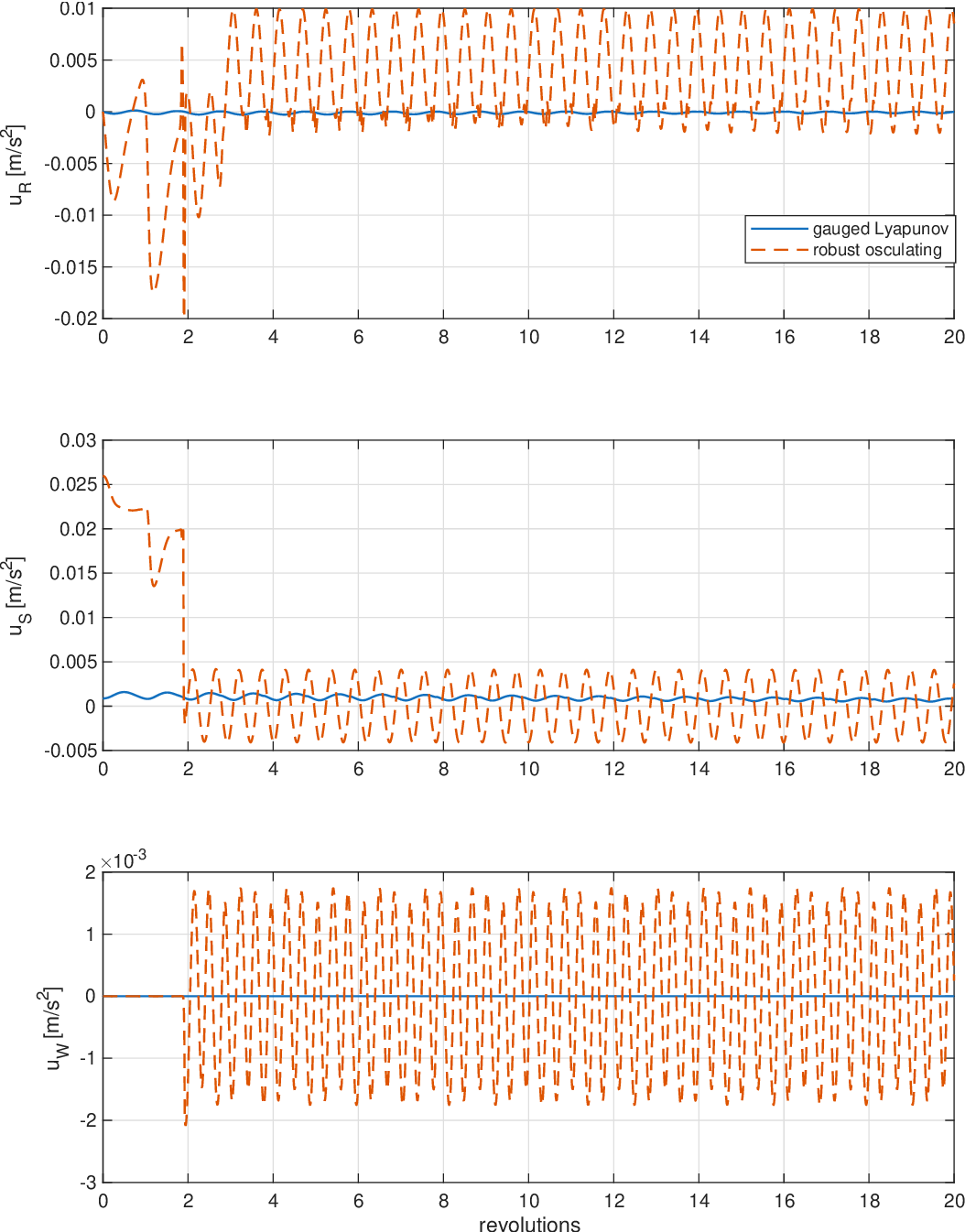}
        \caption{RSW control acceleration components}
        \label{fig:robust2}
    \end{subfigure}
    \caption{Performance of the baseline Lyapunov robust controller}
    \label{fig:main-cluster}
\end{figure}

We will present simulation results performed with the robust Lyapunov controller \cref{eq:robust_ideal}, developed in \cref{sec:sim_models}, and compare the performance to the GOE-based transfer discussed in the previous subsection. The transfer scenario is identical to the previous scenario, with the simulation parameters given in \cref{tab:sim_parameters}. Figure \ref{fig:robust1} shows the time histories of the controlled osculating elements -- semimajor axis, eccentricity and inclination. Convergence is much faster than in the GOE-based control, after about 2 orbital periods; however, this comes at an evident price in control acceleration magnitude. The RSW control acceleration components are shown in \cref{fig:robust2}, together with the control acceleration components obtained with the GOE-based controller. The maximum control acceleration is 0.026 $\mathrm{m}/\mathrm{s}^2$, which is about 16 times larger than the maximum acceleration obtained with the GOE-based controller, and is unrealizable with conventional electric propulsion systems.

It is important to note that the large acceleration magnitude obtained with the robust controller is inherent to the controller structure, and cannot be considerable affected by changing the control gain $\mathbf K_r$.
Outside the boundary layer, the two terms in \cref{eq:robust_boundary} are collinear. 
For scalar $K_r$, define
\begin{equation}
\chi_0\equiv\frac{K_r\norm{\bmb_r(0)}}{\bar d_{J_2}(r_0)}.
\label{eq:chi0}
\end{equation}
When $\chi_0\ll1$, the perturbation-bound term controls the initial transient. As the error decreases, $K_r\norm{\bmb_r}$ decreases while $\bar d_{J_2}$ remains finite, so dominance increases. Inside the boundary layer, the robust term is equivalent to the linear gain
\begin{equation}
K_{\mathrm{bl}}(r)=\frac{\bar d_{J_2}(r)}{\varepsilon_r}.
\label{eq:Kbl}
\end{equation}
The relevant local ratio is
\begin{equation}
\chi_{\mathrm{bl}}=\frac{K_r\varepsilon_r}{\bar d_{J_2}(r_d)}.
\label{eq:chibl}
\end{equation}
If $\chi_{\mathrm{bl}}\ll1$, terminal convergence and the ultimate neighborhood are governed by $\varepsilon_r$, not by $K_r$. Thus, changes in $K_r$ have almost no observable influence on convergence.

\FloatBarrier
\section{Conclusions}\label{sec:conclusions}

This paper formulated the perturbed low-thrust orbital transfer problem in gauged orbital elements (GOEs), which are non-osculating orbital elements obtained by deviating from the standard osculation constraint widely used in orbital mechanics.  The gauge-generalized orbital variational equations were expressed in exact inertial and RSW matrix forms. The control construction selected the gauge so that the perturbation-plus-gauge term is tangent to the level sets of a quadratic orbital-error function. This removes the perturbation term from the derivative of the Lyapunov function, which yields a feedback control law for the orbital transfer that renders the Lyapunov derivative nonpositive.

The suggested formulation supplies a generic analytical pathway for incorporating arbitrary modeled perturbations into closed-loop orbital transfer without requiring their physical cancellation in the feedback law. Gauged orbital elements provide a deliberate non-osculating coordinate representation; they do not modify the physical trajectory or force model. The gauge function removes the perturbation contribution from the Lyapunov derivative mathematically, while the baseline robust osculating controller, derived for performance comparison, attempts to dominate the perturbation physically through thrust.

The gauge equation used for the construction of has a compatibility singularity. A boundary layer prevents numerical failure, but changes exact stability to practical stability statement unless stronger compatibility conditions are enforced. In the case of the $J_2$ perturbation, GOEs and osculating elements differ by $O(J_2)$. Their mean difference is also generically $O(J_2)$. A one-orbit bias calibration can be used to map a desired osculating target to an appropriate GOE target.

\section*{Appendix: The Gauge-Shaping Vector}

Consider the gauge family of \cref{eq:q_general},
\begin{equation}
{}^{\Rfrm}\vec q
=
{}^{\Rfrm}\vec d
+
\frac{\vec b}{\vec b{\trans}\vec b}
\,\vec c{\trans}{}^{\Rfrm}\vec\Phi
+
\vec N_b\vec\eta,
\qquad
\vec N_b
=
\vec I-
\frac{\vec b\vec b{\trans}}{\vec b{\trans}\vec b},
\label{eq:gauge-family}
\end{equation}
Because
\begin{equation}
\vec b{\trans}\vec N_b=\vec 0{\trans},
\end{equation}
any choice of $\vec\eta$ leaves the primary orbital-error Lyapunov derivative unchanged:
\begin{equation}
\dot V=-\vec b{\trans}\vec K\vec b\le 0.
\end{equation}
Therefore, the vector $\vec\eta$ shapes the internal gauge dynamics without modifying the nominal Lyapunov-neutrality condition. For the RSW-resolved gauge velocity, the component dynamics are
\begin{equation}\label{eq:app1}
{}^{\Rfrm}\dot{\vec\Phi}
=
{}^{\Rfrm}\vec q
-
{}^{\Rfrm}\vec\omega_{\Rfrm/\Ifrm}\times{}^{\Rfrm}\vec\Phi.
\end{equation}
We now omit the superscript ${\Rfrm}$ for notation simplicity, and consider two choices of $\vec\eta$. With
\begin{equation}
\vec\eta=\vec 0,
\end{equation}
no explicit damping is applied to the gauge state. For
\begin{equation}
V_{\Phi}=\frac12\vec\Phi{\trans}\vec\Phi,
\end{equation}
the derivative is
\begin{equation}
\dot V_{\Phi}
=
\vec\Phi{\trans}\vec d
+
\frac{(\vec b{\trans}\vec\Phi)
      (\vec c{\trans}\vec\Phi)}
     {\vec b{\trans}\vec b},
\label{eq:vphi-eta-zero}
\end{equation}
which has no definite sign. Consequently, $\vec\eta=\vec 0$ does not guarantee boundedness, decay, or asymptotic stability of the gauge dynamics. Under a periodic perturbation such as $J_2$, the gauge may exhibit a bounded periodic response, but this behavior must be verified for the particular orbit. Now, let
\begin{equation}
\vec\eta=-k_{\Phi}\vec\Phi,
\qquad k_{\Phi}>0,
\end{equation}
where $k_{\Phi}$ has units of inverse time. The effective free-gauge contribution is
\begin{equation}
\vec N_b\vec\eta
=-k_{\Phi}\vec N_b\vec\Phi.
\end{equation}
Hence,
\begin{equation}
\dot V_{\Phi}
=
\vec\Phi{\trans}\vec d
+
\frac{(\vec b{\trans}\vec\Phi)
      (\vec c{\trans}\vec\Phi)}
     {\vec b{\trans}\vec b}
-
k_{\Phi}\|\vec N_b\vec\Phi\|^{2}.
\label{eq:vphi-damped}
\end{equation}
The final term dissipates the two gauge components orthogonal to $\vec b$. Thus, this choice is expected to reduce the gauge magnitude and suppress oscillations. It does not, however, generally imply
$\vec\Phi\rightarrow\vec 0$. The component parallel to $\vec b$ is not directly damped, and a persistent perturbation continually forces the gauge subsystem. 

%

\section*{Acknowledgements}

This work was supported by internal Technion funds. I wish to acknowledge Michael Efroimsky, who introduced me to the concept of gauge symmetry in orbital mechanics over two decades ago. Thanks to Vladimir Martinusi for cross-verifying the symbolic derivation of the gauge-generalized Gauss equations.

\bibliography{perturbed_orbital_transfer_goe}

@article{GurfilEfroimsky2022,
  author  = {Gurfil, Pini and Efroimsky, Michael},
  title   = {Analysis of the {PPN} Two-Body Problem Using Non-Osculating Orbital Elements},
  journal = {Advances in Space Research},
  year    = {2022},
  volume  = {69},
  number  = {2},
  pages   = {538--553},
  doi     = {10.1016/j.asr.2021.09.009}
}

@article{Efroimsky2005,
  author  = {Efroimsky, Michael},
  title   = {Gauge Freedom in Orbital Mechanics},
  journal = {Annals of the New York Academy of Sciences},
  year    = {2005},
  volume  = {1065},
  number  = {1},
  pages   = {346--374},
  doi     = {10.1196/annals.1370.016}
}

@article{EfroimskyGoldreich2003,
  author  = {Efroimsky, Michael and Goldreich, Peter},
  title   = {Gauge Symmetry of the {$N$}-Body Problem in the {Hamilton--Jacobi} Approach},
  journal = {Journal of Mathematical Physics},
  year    = {2003},
  volume  = {44},
  number  = {12},
  pages   = {5958--5977},
  doi     = {10.1063/1.1622447}
}

@article{EfroimskyGoldreich2004,
  author  = {Efroimsky, Michael and Goldreich, Peter},
  title   = {Gauge Freedom in the {$N$}-Body Problem of Celestial Mechanics},
  journal = {Astronomy \& Astrophysics},
  year    = {2004},
  volume  = {415},
  pages   = {1187--1199},
  doi     = {10.1051/0004-6361:20034058}
}

@article{Efroimsky2005Precessing,
  author  = {Efroimsky, Michael},
  title   = {Long-Term Evolution of Orbits about a Precessing Oblate Planet. I. The Case of Uniform Precession},
  journal = {Celestial Mechanics and Dynamical Astronomy},
  year    = {2005},
  volume  = {91},
  pages   = {75--108},
  doi     = {10.1007/s10569-004-2415-z}
}

@article{Gurfil2004J2,
  author  = {Gurfil, Pini},
  title   = {Analysis of {$J_2$}-Perturbed Motion Using Mean Non-Osculating Orbital Elements},
  journal = {Celestial Mechanics and Dynamical Astronomy},
  year    = {2004},
  volume  = {90},
  number  = {3--4},
  pages   = {289--306},
  doi     = {10.1007/s10569-004-0890-x}
}

@article{GurfilBelyanin2008,
  author  = {Gurfil, Pini and Belyanin, Sofia},
  title   = {The Gauge-Generalized {Gyld\'en--Meshcherskii} Problem},
  journal = {Advances in Space Research},
  year    = {2008},
  volume  = {42},
  number  = {8},
  pages   = {1313--1317},
  doi     = {10.1016/j.asr.2008.01.019}
}

@article{Gurfil2007Gauge,
  author  = {Gurfil, Pini},
  title   = {Gauge Theory for Finite-Dimensional Dynamical Systems},
  journal = {Chaos},
  year    = {2007},
  volume  = {17},
  number  = {2},
  pages   = {023107},
  doi     = {10.1063/1.2720098}
}

@inproceedings{Gurfil2007Rescriptive,
  author    = {Gurfil, Pini},
  title     = {Rescriptive and Descriptive Gauge Symmetry in Finite-Dimensional Dynamical Systems},
  booktitle = {AIP Conference Proceedings},
  year      = {2007},
  volume    = {886},
  number    = {1},
  pages     = {42--49},
  doi       = {10.1063/1.2710043}
}

@book{GurfilSeidelmann2016,
  author    = {Gurfil, Pini and Seidelmann, P. Kenneth},
  title     = {Celestial Mechanics and Astrodynamics: Theory and Practice},
  publisher = {Springer},
  address   = {Berlin, Heidelberg},
  year      = {2016},
  doi       = {10.1007/978-3-662-50370-6}
}

@article{Gurfil2003Control,
  author  = {Gurfil, Pini},
  title   = {Control-Theoretic Analysis of Low-Thrust Orbital Transfer Using Orbital Elements},
  journal = {Journal of Guidance, Control, and Dynamics},
  year    = {2003},
  volume  = {26},
  number  = {6},
  pages   = {979--983},
  doi     = {10.2514/2.6926}
}

@article{Gurfil2007LowThrust,
  author  = {Gurfil, Pini},
  title   = {Nonlinear Feedback Control of Low-Thrust Orbital Transfer in a Central Gravitational Field},
  journal = {Acta Astronautica},
  year    = {2007},
  volume  = {60},
  number  = {8--9},
  pages   = {631--648},
  doi     = {10.1016/j.actaastro.2006.10.001}
}

@article{PushkovEtAl2025,
  author  = {Pushkov, Michal and Balakrishnan, Shribharath and Gurfil, Pini},
  title   = {Constant-Magnitude Low-Thrust Orbital Transfer with Final-Approach Targeting},
  journal = {Acta Astronautica},
  year    = {2025},
  volume  = {235},
  pages   = {275--287},
  doi     = {10.1016/j.actaastro.2025.05.038}
}

@article{Kechichian1997,
  author  = {K\'echichian, Jean A.},
  title   = {Reformulation of {Edelbaum}'s Low-Thrust Transfer Problem Using Optimal Control Theory},
  journal = {Journal of Guidance, Control, and Dynamics},
  year    = {1997},
  volume  = {20},
  number  = {5},
  pages   = {988--994},
  doi     = {10.2514/2.4145}
}

@article{Kechichian2006,
  author  = {K\'echichian, Jean A.},
  title   = {Optimal Altitude-Constrained Low-Thrust Transfer Between Inclined Circular Orbits},
  journal = {The Journal of the Astronautical Sciences},
  year    = {2006},
  volume  = {54},
  pages   = {485--503},
  doi     = {10.1007/BF03256502}
}

@article{HermanSpencer2002,
  author  = {Herman, Albert L. and Spencer, David B.},
  title   = {Optimal, Low-Thrust Earth-Orbit Transfers Using Higher-Order Collocation Methods},
  journal = {Journal of Guidance, Control, and Dynamics},
  year    = {2002},
  volume  = {25},
  number  = {1},
  pages   = {40--47},
  doi     = {10.2514/2.4873}
}

@inproceedings{Petropoulos2004,
  author    = {Petropoulos, Anastassios E.},
  title     = {Low-Thrust Orbit Transfers Using Candidate {Lyapunov} Functions with a Mechanism for Coasting},
  booktitle = {AIAA/AAS Astrodynamics Specialist Conference and Exhibit},
  year      = {2004},
  pages     = {AIAA 2004-5089},
  doi       = {10.2514/6.2004-5089}
}

@article{CasalinoColasurdo2007,
  author  = {Casalino, Lorenzo and Colasurdo, Guido},
  title   = {Improved {Edelbaum}'s Approach to Optimize Low Earth/Geostationary Orbits Low-Thrust Transfers},
  journal = {Journal of Guidance, Control, and Dynamics},
  year    = {2007},
  volume  = {30},
  number  = {5},
  pages   = {1504--1511},
  doi     = {10.2514/1.28694}
}

@article{Cerf2016,
  author  = {Cerf, Max},
  title   = {Low-Thrust Transfer Between Circular Orbits Using Natural Precession},
  journal = {Journal of Guidance, Control, and Dynamics},
  year    = {2016},
  volume  = {39},
  number  = {10},
  pages   = {2232--2239},
  doi     = {10.2514/1.G001331}
}

@article{WenEtAl2021,
  author  = {Wen, Changxuan and Zhang, Chen and Cheng, Yu and Qiao, Dong},
  title   = {Low-Thrust Transfer Between Circular Orbits Using Natural Precession and Yaw-Switch Steering},
  journal = {Journal of Guidance, Control, and Dynamics},
  year    = {2021},
  volume  = {44},
  number  = {7},
  pages   = {1371--1378},
  doi     = {10.2514/1.G005790}
}

@article{BauEtAl2021,
  author  = {Ba\`u, Giulio and Hernando-Ayuso, Javier and Bombardelli, Claudio},
  title   = {A Generalization of the Equinoctial Orbital Elements},
  journal = {Celestial Mechanics and Dynamical Astronomy},
  year    = {2021},
  volume  = {133},
  pages   = {50},
  doi     = {10.1007/s10569-021-10049-1}
}

@article{HernandoAyusoEtAl2023,
  author  = {Hernando-Ayuso, Javier and Bombardelli, Claudio and Ba\`u, Giulio and Mart\'inez-Cacho, Alicia},
  title   = {Near-Linear Orbit Uncertainty Propagation Using the Generalized Equinoctial Orbital Elements},
  journal = {Journal of Guidance, Control, and Dynamics},
  year    = {2023},
  volume  = {46},
  number  = {4},
  pages   = {654--665},
  doi     = {10.2514/1.G006864}
}

@article{Brouwer1959,
  author  = {Brouwer, Dirk},
  title   = {Solution of the Problem of Artificial Satellite Theory Without Drag},
  journal = {The Astronomical Journal},
  year    = {1959},
  volume  = {64},
  pages   = {378--397},
  doi     = {10.1086/107958}
}

@article{JurdjevicQuinn1978,
  author  = {Jurdjevic, Velimir and Quinn, John P.},
  title   = {Controllability and Stability},
  journal = {Journal of Differential Equations},
  year    = {1978},
  volume  = {28},
  number  = {3},
  pages   = {381--389},
  doi     = {10.1016/0022-0396(78)90135-3}
}

@article{LaSalle1960,
  author  = {LaSalle, Joseph P.},
  title   = {Some Extensions of {Liapunov}'s Second Method},
  journal = {IRE Transactions on Circuit Theory},
  year    = {1960},
  volume  = {7},
  number  = {4},
  pages   = {520--527},
  doi     = {10.1109/TCT.1960.1086720}
}

@article{DosopoulouKalogera2016,
  author  = {Dosopoulou, Fani and Kalogera, Vicky},
  title   = {Orbital Evolution of Mass-Transferring Eccentric Binary Systems. I. Phase-Dependent Evolution},
  journal = {The Astrophysical Journal},
  year    = {2016},
  volume  = {825},
  number  = {1},
  pages   = {70},
  doi     = {10.3847/0004-637X/825/1/70}
}

@inbook{Battin,
  title = {An Introduction to the Mathematics and Methods of Astrodynamics},
  author = {Battin, Richard H.},
  year = {1999},
  publisher = {American Institute of Aeronautics and Astronautics},
  series = {AIAA Education Series},
   address = {Reston, VA},
   pages = {476--483},
doi = {10.2514/4.861543 }
}

@book{meyer2023matrix,
  title={Matrix analysis and applied linear algebra},
  author={Meyer, Carl D},
  year={2023},
  publisher={SIAM},
  address = {Philadelphia, PA},
  doi = {10.1137/1.9781611977448}
}

@article{Shahid2014,
  title = {Guidance for Scatter-Regather Maneuvers of Disaggregated Satellites},
  author = {Shahid, Kamran and Gurfil, Pini},
  year = {2014},
  journal = {IEEE Transactions on Aerospace and Electronic Systems},
  volume = {50},
  number = {4},
  pages = {3235--3243},
  doi = {10.1109/TAES.2014.120605}
}

@article{CorlessLeitmann1981,
  author  = {Corless, Martin and Leitmann, George},
  title   = {Continuous State Feedback Guaranteeing Uniform Ultimate Boundedness for Uncertain Dynamic Systems},
  journal = {IEEE Transactions on Automatic Control},
  year    = {1981},
  volume  = {26},
  number  = {5},
  pages   = {1139--1144},
  doi     = {10.1109/TAC.1981.1102785}
}

@article{dong2025resonant,
  title={Resonant Control of Low-Thrust Transfer with {$J_2$} Perturbation},
  author={Dong, Yue and Shang, Haibin and Yu, Zhitong},
  journal={Journal of Guidance, Control, and Dynamics},
  volume={48},
  number={3},
  pages={656--667},
  year={2025},
  doi={10.2514/1.G008507}
}

\end{document}